\documentclass[a4paper,superscriptaddress,aps,pra,twocolumn,floatfix,nofootinbib]{revtex4-1}
\usepackage[utf8]{inputenc}
\usepackage{amsmath}
\usepackage{amssymb}
\usepackage{graphicx}
\usepackage[hidelinks]{hyperref}
\usepackage{cleveref}
\usepackage{xcolor}
\usepackage{cancel}
\usepackage{booktabs}
\usepackage{ulem}

\usepackage{feynmp-auto}
\usepackage{lipsum}

\newcommand{\dvc}{\Delta v_{\rm c}}

\newcommand{\vS}{\bar v_S}

\newcommand{\lcpq}{Univ Toulouse, CNRS, Laboratoire de Chimie et Physique Quantiques, Toulouse, France}
\newcommand{\lpt}{Univ Toulouse, CNRS, Laboratoire de Physique Th\'eorique, Toulouse, France}

\makeatletter\@booleanfalse\footinbib@sw\makeatother 
\setcitestyle{numbers,square,citesep={,},aysep={,},yysep={,}}
\begin{document}

\title{Sham-Schl\"uter equation with the multichannel Dyson self-energy:\\
a study on the asymmetric Hubbard dimer}
\author{J. Arjan Berger}
\email{arjan.berger@irsamc.ups-tlse.fr}
\affiliation{\lcpq}
\author{Pina Romaniello}
\email{pina.romaniello@irsamc.ups-tlse.fr}
\affiliation{\lpt}

\begin{abstract}
The Sham-Schl\"uter (SS) equation links the exchange-correlation potential ($v_{xc}$) of density-functional theory to the self-energy of many-body perturbation theory.
We use this equation to study the $v_{xc}$ obtained from the self-energy of the multichannel Dyson equation (MCDE) approach,
which couples two or more $n$-body Green's functions to explicitly account for correlation effects.
Here we focus in particular on the coupling between the one- and three-body Green's functions. For the asymmetric Hubbard dimer we solve the linearized SS equation
analytically, with the self-energy obtained from the Kohn-Sham Green's function, both with its full frequency dependence and in static
approximations, and compare the resulting $v_{xc}$ with the exact and $GW$ results. The correlation potential derived from the MCDE self-energy is exact at second
order in the interaction and has the exact low-density limit. For weak and moderate interaction it is more accurate
than the $GW$ potential, owing to its richer three-particle channel. Importantly, a static MCDE self-energy evaluated at the Kohn-Sham mid-gap gives almost the same potential
as the dynamic self-energy, which considerably simplifies its evaluation.
The associated derivative discontinuity, evaluated at first order, instead requires the full frequency dependence of the self-energy and is accurate only for weak interaction.
For strong interaction, the correlation potentials and derivative discontinuities obtained with both the MCDE and the $GW$ self-energies are poor. Moreover, when the SS equation is solved self-consistently, the approximate potential can violate the one-to-one map between potential and density of the Hohenberg-Kohn theorem, which leads to several self-consistent densities for the same external potential. The SS equation thus provides both a route to
correlation potentials from many-body perturbation theory and a stringent test of the MCDE self-energy.
\end{abstract}
\maketitle

\section{Introduction}
Density functional theory (DFT) provides a powerful framework for the description of the electronic structure of interacting many-electron systems \cite{HK64,KS65}. Its practical success relies on replacing the interacting many-body problem by an auxiliary system of noninteracting electrons moving in a local effective potential. The central quantity of this Kohn-Sham (KS) construction is the exchange-correlation potential $v_{xc}(\mathbf r)$, which incorporates all effects beyond the external and Hartree potentials. While the exact $v_{xc}$ is formally defined as the functional derivative of the universal exchange-correlation energy, its explicit form is generally unknown, and practical approximations must balance accuracy, computational cost, and the fulfillment of exact constraints \cite{Becke93,Becke14}.

An alternative approach to describing interacting electronic systems is provided by many-body perturbation theory (MBPT), in which the central quantity is the one-body Green's function \cite{Hedin65,Onida02,Golze19}. In this framework, electron-electron interactions are described by the self-energy $\Sigma(\mathbf r,\mathbf r',\omega)$, which is, in general, both nonlocal and frequency dependent. This frequency dependence allows the self-energy to describe dynamical effects such as quasiparticle renormalization, finite lifetimes, and satellite structures, which are absent from the KS description, since the KS potential is static and local and its eigenvalues are real one-particle energies. 
Accordingly, the exact KS potential is designed to explicitly reproduce only the ground-state density, the basic variable of DFT, whereas the Green's function also contains the charged excitation spectrum of the system.

The Sham-Schl\"uter (SS) equation \cite{ShamSchluter83,Godby87} establishes a formal connection between these two frameworks. For a given approximation to the self-energy, it determines the local potential whose KS Green's function yields the same density as the Green's function obtained from that self-energy through the Dyson equation.
In its linearized form, the SS equation resembles an optimized-effective-potential equation \cite{SharpHorton53,TalmanShadwick76,KummelKronik08} in which a nonlocal and frequency-dependent self-energy is mapped onto a static local potential. This construction has been extensively employed with different approximations to the self-energy \cite{Godby86,Godby87,Casida95,Gruning06,HellgrenBarth07}, providing a route to incorporate many-body information into an effective KS potential. Three features of the exact functional are
particularly demanding to reproduce: the asymptotic behaviour of $v_{xc}$ in regions where the density is
depleted, the derivative discontinuity of the xc potential, and the piecewise-linear dependence of
the energy on the particle number, from which the discontinuity originates \cite{PPLB82,PerdewLevy83,MoriSanchez08}.

In this work, we apply this strategy to the multichannel Dyson equation (MCDE) framework \cite{Riva23,Riva24,Riva25,Paggi25,sellie_prb26}. MCDE couples two or more independent-particle many-body Green's functions through a multichannel self-energy. In particular, the (3,1)-MCDE, where 3 and 1 indicate the order of the highest-order Green's function considered in the MCDE and the change in the number of electrons in the process described, respectively, simulates photoemission spectra by coupling a one-body and a three-body independent-particle Green's function \cite{SciPost_Riva,Riva23,Riva25,Paggi25,Demartini_JCTC2026,keizer2026,paggi2026}. The corresponding one-body self-energy describes richer physics than the $GW$
self-energy \cite{Hedin65,HedinLundqvist69,Aryasetiawan98,Golze19}, since it also contains ladder diagrams. In its original formulation, built on the self-consistent Hartree-Fock (HF) Green's function, it is exact for the symmetric Hubbard dimer at quarter and half filling \cite{Riva23}.
The Hubbard dimer is a standard test case for both DFT \cite{Carrascal15,Fuks13,Deur17,Vanzini18,SagredoBurke20} and MBPT
\cite{Romaniello09,Romaniello12,Orlando23,ElSahili_JCTC2024,Riva25,Paggi25}: it has an exact solution, and the density is determined by a single number, i.e., the occupation $n_1$ of one site (with the occupation of the second site being $n_2 = 2 - n_1$ at half filling).
Here we use the asymmetric Hubbard dimer, with a potential difference $\Delta v$ between the two sites, to study the SS equation with the MCDE self-energy.
In the symmetric dimer $n_1=1$ is fixed by symmetry and the correlation potential is a constant, which does not affect the density, so that the SS equation has nothing to determine.
The asymmetry gives a non-trivial density and correlation potential, and, by varying $\Delta v$ and $U$, it spans the range from weak to strong correlation,
away from the symmetric point where the HF-based MCDE is known to be exact \cite{Riva23}.

The SS equation thus connects the MCDE with a local KS potential, and the insight goes both ways. For DFT, it shows how properties of the one-body self-energy, such as its order in the interaction and its frequency dependence, are transferred to the correlation potential, to the derivative discontinuity and to the self-consistent density. For the MCDE, it provides a test of the self-energy beyond quasiparticle and satellite energies.

The paper is organized as follows. In Sec.~\ref{Theory}, we derive the Sham-Schl\"uter equation using the (3,1)-MCDE self-energy, considering both the fully dynamical case and several approximations aimed at simplifying its numerical evaluation. Since the SS equation is based on the KS Green's function $G_{\rm KS}$, the propagators of the (3,1)-MCDE are built from $G_{\rm KS}$, instead of the HF one used in the original formulation. The new element of this work is the form of the SS equation on the dimer, which we derive in the site basis (see Sec.~\ref{sec:SS}). The exact solution of the dimer, the exact KS quantities and the one-shot $GW$ (G$_0$W$_0$) approximation on this model are already reported in the literature \cite{Carrascal15,Carrascal18,Fuks14,Romaniello09,Vanzini18,DiSabatino21,Orlando23}. Here we only collect the key equations that are needed for the discussion and the visualization of the results (see Sec.~\ref{sec:model} and Appendix~\ref{app:dimerSS}). In Sec.~\ref{Illustration}, we report our results for the correlation potential, including its weak-interaction and low-density limits and the comparison with G$_0$W$_0$, for the impact of self-consistency, for the derivative discontinuity, and for the gaps and the slopes of $E(N)$.  Finally, we present our conclusions in Sec.~\ref{Conclusions}.
Throughout the paper we use Hartree atomic units ($\hbar=e=m_e=1$). For the Hubbard dimer all energies, i.e., the interaction $U$, the potentials, the self-energies and the gaps, are given in units of the hopping parameter $t$.

\section{Theory and methods\label{Theory}}
\subsection{Sham-Schl\"uter equation}\label{sec:SSgeneral}
We denote by $x=(\mathbf r,\sigma)$ a space-spin coordinate and by $\eta\to0^+$ a positive infinitesimal.
The Sham-Schl\"uter equation links the exchange-correlation potential $v_{xc}$ of DFT to the self-energy of MBPT. We write the self-energy as the Hartree potential plus an exchange-correlation part $\Sigma_{xc}$, which plays the role of $v_{xc}$.
The SS equation requires that the KS Green's function $G_{\text{KS}}$ and the Green's function $G$ obtained from $\Sigma_{xc}$ through the Dyson equation give the same density \cite{ShamSchluter83,Godby87}.
The KS Green's function can be written as
\begin{equation}
G_{\text{KS}}(x_1,x_2;\omega)=\sum_p\frac{\phi_p(x_1)\phi^*_p(x_2)}{\omega-\epsilon_p-i\eta\,\text{sgn}(\epsilon_p-\mu)},
\label{Eqn:GKS}
\end{equation}
where $\phi_p$ and $\epsilon_p$ are the KS orbitals and energies and $\mu$ is the chemical potential. Here and in the following, $p,q,\dots$ denote generic orbitals.
In practical applications, the Sham-Schl\"uter equation is used in its linearized version, where $G$ is replaced by $G_{\text{KS}}$ everywhere, including in the
functional dependence of the self-energy $\Sigma_{xc}[G]\rightarrow\Sigma_{xc}[G_{\text{KS}}]$, which gives
\begin{align}
&\int  dx_3 v_{xc}(x_3)\chi_{\text{KS}}(x_1,x_3;\omega=0)=-\frac{i}{2\pi}\int d \omega dx_3 dx_4\nonumber\\
&\times e^{i\omega\eta}G_{\text{KS}}(x_1,x_3;\omega)\Sigma_{xc}(x_3,x_4;\omega[G_{\text{KS}}])G_{\text{KS}}(x_4,x_1;\omega),
\label{Eqn:SS_lin}
\end{align}
where
\begin{align}
\chi_{\text{KS}}(x_1,x_3;0)&=-\frac{i}{2\pi}\!\int\! d\omega\,e^{i\omega\eta}\nonumber\\
&\quad\times G_{\text{KS}}(x_1,x_3;\omega)G_{\text{KS}}(x_3,x_1;\omega)\nonumber
\end{align}
is the static density-density response function of the KS system.
The linearized Sham-Schl\"uter equation, Eq.~(\ref{Eqn:SS_lin}), is still a nonlinear equation in $v_{xc}$.
Given an approximation to the self-energy, Eq.~(\ref{Eqn:SS_lin}) allows one to obtain the corresponding
exchange-correlation potential $v_{xc}$. This potential yields the same density up to first order in the difference $(\Sigma_{xc}-v_{xc})$.

The linearized SS equation has the same form as the central equation of the optimized effective potential method (OEP) \cite{SharpHorton53,TalmanShadwick76,KummelKronik08}.  Indeed, it can be derived as an OEP equation by requiring that a variational energy functional of the Green's function, such as the Klein functional, be stationary with respect to variations of the KS potential \cite{Casida95,HellgrenBarth07}.  In particular, if one approximates $\Sigma_{xc}$ in Eq.~(\ref{Eqn:SS_lin}) as the exchange contribution only, i.e.
\begin{equation}
\Sigma_x(x_1,x_2)=iv(\mathbf{r}_1,\mathbf{r}_2)G_{\text{KS}}(x_1,x_2;0^-),
\label{Eqn:Sigx}
\end{equation}
with $v(\mathbf{r}_1,\mathbf{r}_2)=1/|\mathbf{r}_1-\mathbf{r}_2|$ the Coulomb interaction, then one recovers the exact-exchange approximation to $v_{xc}$ \cite{TalmanShadwick76,Stadele97,Gorling99,KummelKronik08}, which simple model potentials aim to reproduce at a lower cost \cite{BeckeJohnson06}.

Let us write the general xc self-energy as $\Sigma_{xc}(\omega)=\Sigma_0+M(\omega)$, where $\Sigma_0$ and $M(\omega)$ are the frequency-independent and frequency-dependent contributions, respectively, with
\begin{align}
\Sigma_0(x_3,x_4)&=\sum_{pq} \phi_p(x_3)\phi^*_q(x_4)\Sigma_{0,pq}\label{Eqn:SS_static}\\
M(x_3,x_4;\omega)&=\sum_{pq}\phi_p(x_3)\phi^*_q(x_4)\nonumber\\
&\quad\times\sum_\lambda\frac{\tilde{A}_{p\lambda} \tilde{A}^*_{q\lambda}}{\omega-E_\lambda+i\eta\, \text{sgn} (E_\lambda-\mu)}.\label{Eqn:SS_dyn}
 \end{align}
Here $\Sigma_{0,pq}$ are the matrix elements of $\Sigma_0$ in the KS orbitals, $E_\lambda$ are the poles of $M(\omega)$ and $\tilde A_{p\lambda}$ the corresponding amplitudes. For the (3,1)-MCDE they are given in Sec.~\ref{sec:MCDEgeneral}.
Inserting Eqs.~(\ref{Eqn:SS_static}) and (\ref{Eqn:SS_dyn}) into Eq.~(\ref{Eqn:SS_lin}) and integrating over the frequency by residues expresses the right-hand side
in terms of the KS orbitals and energies, the matrix elements $\Sigma_{0,pq}$, the poles $E_\lambda$ and the amplitudes $\tilde A_{p\lambda}$. The
resulting general expressions, and their form for the dimer, are given in Appendix~\ref{app:dimerSS}.

\subsection{The (3,1) multichannel Dyson equation}\label{sec:MCDEgeneral}
The (3,1)-MCDE describes the removal or addition of an electron by coupling the HF one-body Green's function (1-GF) $G^{0,1p}$ to the
two-electron-one-hole (2e1h) and two-hole-one-electron (2h1e) channels of the HF three-body Green's function (3-GF) $G^{0,3p}$
\cite{Riva23,Riva24,Riva25,Paggi25,paggi2026}. The one- and three-particle spaces are coupled through a multichannel Dyson equation,
whose multichannel self-energy is approximated to first order in the Coulomb interaction. The (3,1)-MCDE can hence be recast as an eigenvalue problem
\cite{Riva24,paggi2026} for the effective Hamiltonian
\begin{equation}
H_{\text{eff}}=\begin{pmatrix}H^{1p}&H^{1p/3p}\\ H^{3p/1p}&H^{3p}\end{pmatrix},
\label{Eqn:SigmacHeff}
\end{equation}
whose blocks are
\begin{align}
H^{1p}_{pq}&=\epsilon_p\delta_{pq}+(\Sigma_x-v_{xc})_{pq},\label{Eqn:Heff}\\
H^{1p/3p}_{p;tuv}&=(f_t-f_v)(f_u-f_v)\,\Sigma^{1p/3p}_{p;tuv},\\
H^{3p/1p}_{qrs;p}&=(f_q-f_s)(f_r-f_s)\,\Sigma^{3p/1p}_{qrs;p},\\
H^{3p}_{qrs;tuv}&=(\epsilon_q+\epsilon_r-\epsilon_s)\,\delta_{qt}\delta_{ru}\delta_{sv}\nonumber\\
&\quad+(f_q-f_s)(f_r-f_s)\,\Sigma^{3p}_{qrs;tuv},\label{Eqn:H3p}
\end{align}
where $f_p$ and $\epsilon_p$ are the occupation number and energy, respectively, of the spin-orbital $\phi_p$. At $T=0$~K, which is the case
treated here, the occupation numbers are 1 for occupied orbitals and 0 for unoccupied orbitals. The conditions on the spin-orbitals $q>r$ and $t>u$ in
Eq.~(\ref{Eqn:H3p}) prevent the double counting of contributions. The various contributions to the multichannel self-energy are given by
\begin{align}
\Sigma^{1p/3p}_{p;tuv}&=\bar v_{pvut}, \label{selfcoupling:eq} \\
\Sigma^{3p/1p}_{qrs;p}&=\bar v_{qrsp}, \label{selfcouplingtilde:eq}\\
\Sigma^{3 \text p}_{qrs;tuv}&=\!\! [(1\!-\!f_q)\!(1\!-\!f_r)f_s\!-\!f_qf_r(1\!-\!f_s)][\delta_{sv} \bar v_{qrut} \nonumber \\ &+\!\delta_{tr}\bar v_{qvsu} \!+\! \delta_{qu} \bar v_{rvst} \!-\! \delta_{ru}  \bar v_{qvst} \!-\! \delta_{qt}  \bar v_{rvsu}] ,\label{selfthird:eq}
\end{align}
where the prefactor of $\Sigma^{3p}$ separates the 2e1h from the 2h1e channel, so that the two are not mixed. Here $\bar v_{pqrs}=v_{pqrs}-v_{pqsr}$, with
\begin{equation}
v_{pqrs}=\int dx_1dx_2\, \phi_p^*(x_1)\phi_q^*(x_2)v(\mathbf{r}_1,\mathbf{r}_2)\phi_r(x_2)\phi_s(x_1).
\label{Eqn:vpqrs}
\end{equation}
With a HF reference this eigenvalue problem is equivalent to the two-particle-hole Tamm-Dancoff approximation (2ph-TDA), also known as ADC(2)-X
\cite{Demartini_JCTC2026,keizer2026,paggi2026}. In the context of the linearized SS equation we use KS one-particle energies and orbitals instead of HF quantities.

From the eigenvalues $E_\kappa$ and eigenvectors $A_\kappa$ of $H_{\text{eff}}$, the one-body Green's function is
\begin{equation}
G^{1p}_{pq}(\omega)=\sum_\kappa\frac{A^{p}_\kappa A^{q*}_\kappa}{\omega-E_\kappa+i\eta\,\text{sgn}(E_\kappa-\mu)},
\label{Eqn:G1pHeff}
\end{equation}
where $A^p_\kappa$ is the component of $A_\kappa$ on the one-particle state $p$. The poles with a nonzero weight $\sum_p|A^p_\kappa|^2$ are the quasiparticle and satellite energies.

Equivalently, downfolding $H_{\text{eff}}$ onto the one-particle space \cite{RomanielloBerger2026,paggi2026} gives a Dyson equation for $G^{1p}$ alone,
$G^{1p}=G_{\text{KS}}+G_{\text{KS}}(\Sigma_{xc}-v_{xc})G^{1p}$, with the self-energy
\begin{align}
\Sigma_{xc}(\omega)&=\Sigma_x+M^{\text{MCDE}}(\omega),\label{Eqn:SigmaMCDE}\\
M^{\text{MCDE}}(\omega)&=\Sigma^{1p/3p}\,G^{3p}(\omega)\,\Sigma^{3p/1p},\nonumber
\end{align}
where $G^{3p}=\{[G^{0,3p}]^{-1}-\Sigma^{3p}\}^{-1}$ is the 3-GF dressed by $\Sigma^{3p}$. The poles $E_\lambda$ of $G^{3p}$, and hence of $M^{\text{MCDE}}$, are the eigenvalues of $H^{3p}$,
i.e., the energies of the 3p configurations dressed by $\Sigma^{3p}$, with removal poles $E_\beta$ below
and addition poles $E_\alpha$ above the chemical potential. The matrix $M^{\text{MCDE}}(\omega)$ has therefore the form of Eq.~(\ref{Eqn:SS_dyn}), with amplitudes
\begin{equation}
\tilde A_{p\lambda}=\sum_{qrs}\bar v_{psrq}A^{qrs}_\lambda,
\label{Eqn:Atilde}
\end{equation}
where $A^{qrs}_\lambda$ are the eigenvectors of $H^{3p}$ \cite{Riva24}. In the SS equation the static part of the self-energy is
the exchange, $\Sigma_0=\Sigma_x$, which gives the exact-exchange contribution, while $M^{\text{MCDE}}(\omega)$ enters through $E_\lambda$ and $\tilde A_{p\lambda}$.
The solution of the SS equation with a frequency-dependent self-energy requires all the eigenvalues and eigenvectors of $H^{3p}$, whose dimension grows as the cube of the number of orbitals, and their use in the frequency
integral of Eq.~(\ref{Eqn:SS_lin}). This step is therefore computationally expensive, and we propose two approximations to simplify it. In the static approximation $M^{\text{MCDE}}$ is frozen at a frequency $\omega_0$, so that
$\Sigma_{xc}$ becomes a static nonlocal potential and the frequency integral can be done analytically, as for the exchange. In the diagonal approximation $H^{3p}$ is replaced by its diagonal, which
avoids its diagonalization \cite{keizer2026}. For the Hubbard dimer this approximation is exact.

\subsection{The asymmetric Hubbard dimer}\label{sec:model}
The exact solution of the asymmetric Hubbard dimer and the exact KS quantities are reported in the literature
\cite{Carrascal15,Carrascal18,Fuks14}. We summarize here the quantities that are needed to follow the results. The derivations are given in the appendices.
For all the quantities, i.e., the potential $v_{xc}$ obtained from the SS equation, the derivative discontinuity and the slopes of $E(N)$, we compare the (3,1)-MCDE with the one-shot G$_0$W$_0$ self-energy obtained from the same KS system, whose equations are reported in Appendix~\ref{app:dimerSS}.
Except for the self-consistency test of Sec.~\ref{sec:SCF}, all the self-energies are obtained from the exact $G_{\text{KS}}$ of the given density,
as in the linearized SS equation.

\subsubsection{Model and exact quantities}\label{sec:exact}
The Hamiltonian of the dimer is
\begin{equation}
\hat H=-t\sum_{\sigma}\big(\hat c^\dagger_{1\sigma}\hat c_{2\sigma}+{\text{h.c.}}\big)
+U\sum_{R=1,2}\hat n_{R\uparrow}\hat n_{R\downarrow}+\frac{\Delta v}{2}(\hat n_2-\hat n_1),
\end{equation}
where $t$ is the hopping, $U$ the on-site interaction, $\hat n_{R\sigma}=\hat c^\dagger_{R\sigma}\hat c_{R\sigma}$ and $\hat n_R=\sum_\sigma\hat n_{R\sigma}$,
$\Delta v=v_2-v_1$ is the difference of the on-site external potentials and $v_1+v_2=0$. We study the half-filled case $N=2$, i.e., two electrons in the ground state, for which $n_2=2-n_1$. The ground-state energies
$E_N$ of the dimer with $N=1,2,3$ electrons are obtained by exact diagonalization \cite{Carrascal15}, and the ionization potential and the electron affinity are $I=E_1-E_2$ and $A=E_2-E_3$.

The KS system ($U=0$, same $n_1$) has a bonding orbital $\phi_b$ (occupied) and an antibonding orbital $\phi_a$ (unoccupied), with energies $\epsilon_{b,a}=\vS\mp t/s$, where $s=\sqrt{n_1n_2}$.
The mean KS potential $\vS=(v_{S,1}+v_{S,2})/2$, with $v_{S,R}$ the KS on-site potentials, shifts both levels rigidly and does not affect the density (see Appendix~\ref{app:dimerSS}). It is thus the constant up to which the KS potential, and hence $v_{xc}$, is defined.
We fix it by $\epsilon_b=-I$ \cite{PPLB82,AlmbladhBarth85,Carrascal15}, i.e.\ $\vS=t/s-I$. The quantities computed in this work are the correlation potential, the derivative discontinuity and the slopes of the total energy $E(N)$. The correlation potential is defined as
\begin{equation}
\Delta v_c=\Delta v_s-\Delta v-\Delta v_H-\Delta v_x=-\frac{dE_c}{dn_1},\label{Eqn:dvcexact}
\end{equation}
where $\Delta n=n_1-n_2$ and $\Delta v_s=t\Delta n/s$ is the KS potential difference \cite{Carrascal18,Goossaert26}, $\Delta v_H=-U\Delta n$ and $\Delta v_x=U\Delta n/2$ are the Hartree and exchange potential differences, respectively, and $E_c$ is the correlation energy.

The derivative discontinuity $\Delta_{xc}$ is defined as the difference between the fundamental gap $E_g=I-A$ and the KS gap $E_g^{\text{KS}}=\epsilon_a-\epsilon_b$, which for the dimer reads
\begin{equation}
\Delta_{xc}=E_g-E_g^{\text{KS}}=E_1-2E_2+E_3-\frac{2t}{s}.\label{Eqn:DDexact}
\end{equation}
Finally, the exact total energy $E(N)$ is piecewise linear between integer $N$ \cite{PPLB82}. Its slopes on the two sides of $N=2$ are $-I$ and $-A$, so that the jump of the slope at $N=2$ is the fundamental gap $E_g$.

\subsubsection{SS potential from the (3,1)-MCDE self-energy}\label{sec:solutions}\label{sec:SS}\label{sec:MCDE}\label{sec:GW}
The SS equation determines only the potential difference $\Delta v_{xc}=v_{xc,2}-v_{xc,1}$ of the dimer, because a uniform shift of $v_{xc}$ does not change the site
occupations (see Appendix~\ref{app:dimerSS}). On the dimer the exchange self-energy coincides with the exchange potential, $\Sigma_x=v_x$, so that the approximation
enters only through $\Delta v_c$ (see Appendix~\ref{app:dimerSS}). For each spin $\sigma$, the (3,1)-MCDE built on $G_{\text{KS}}$ is solved in the four-dimensional space spanned by the KS spin-orbitals $b\sigma$ and $a\sigma$ and the 3p configurations
$\beta=(b\bar\sigma\, b\sigma;a\bar\sigma)$ (two holes, one electron) and $\alpha=(a\bar\sigma\, a\sigma;b\bar\sigma)$ (two electrons, one hole), where $\bar\sigma$ is the spin opposite to $\sigma$.
The poles of $G^{3p}$ are
\begin{equation}
E_{\beta,\alpha}=\vS\mp\mathcal E,\qquad
\mathcal E=\frac{3t}{s}+\frac{U\Delta n^{2}}{4}.\label{Eqn:calE}
\end{equation}
With the frequency-dependent (3,1)-MCDE one-body self-energy, the SS equation can be solved analytically [see Eq.~(\ref{Eqn:Rc})]. If the self-energy is frozen at a frequency
$\omega_0$, only the matrix element $\Sigma_{c,ba}(\omega_0)$ between the occupied and the unoccupied KS orbital contributes to the SS equation,
which gives $\Delta v_c=-(2/s)\Sigma_{c,ba}(\omega_0)$ (see Appendix~\ref{app:dimerSS}) and hence
\begin{equation}
\dvc=-\frac{U^{2}n_1n_2\,\Delta n}{2\,\Omega_{\text{eff}}},\qquad \Omega_{\text{eff}}=\mathcal E-\frac{\Delta^{2}}{\mathcal E},\quad \Delta=\omega_0-\vS .
\label{Eqn:w0}
\end{equation}
We consider two choices for $\omega_0$: the KS mid-gap, $\omega_0=\vS$, for which $\Omega_{\text{eff}}=\mathcal E$ is always positive and does not depend on $\vS$, and $\omega_0=0$,
for which $\Omega_{\text{eff}}=\mathcal E-\vS^2/\mathcal E$ depends on $\vS$. Moreover, for $\omega_0=0$, $\Omega_{\text{eff}}$ vanishes whenever $\mathcal E^2=\vS^2$ and, therefore, $\Delta v_c$ diverges.
This happens when the removal energy $E_\beta=\vS-\mathcal E$ is zero (see Appendix~\ref{app:dimerSS}).

\subsubsection{Self-consistency}\label{sec:SCF}
So far, the linearized SS equation has been solved once, with the exact $G_{\text{KS}}$. In a real system, however, the exact $G_{\text{KS}}$ is not known: the self-energy must be built on the KS Green's function
generated by the approximate potential itself, so that the SS equation and the KS equations have to be solved together. To test this practical situation we solve the KS equations self-consistently with the
SS potential, as in an OEP calculation: for a fixed external potential $\Delta v$, the (3,1)-MCDE self-energy is obtained from the $G_{\text{KS}}$ of the current iteration, i.e., of the KS potential obtained at the previous step (starting from the Hartree one), the linearized SS equation gives
the SS correlation potential $\Delta v_c^{\text{SS}}[n_1]$, i.e., the $\Delta v_c$ of Sec.~\ref{sec:SS} evaluated at the density $n_1$ of the current iteration, and the KS equations with this potential give the new density (see Appendix~\ref{app:SCF}). At convergence we obtain
\begin{equation}
\Delta v=\frac{t\,\Delta n}{s}+\frac{U\Delta n}{2}-\Delta v_c^{\text{SS}}[n_1],
\label{Eqn:scffix}
\end{equation}
which is Eq.~(\ref{Eqn:dvcexact}) with $\Delta v_c$ replaced by $\Delta v_c^{\text{SS}}$. A unique self-consistent density exists if the right-hand side of
Eq.~(\ref{Eqn:scffix}) is a monotonic function of $n_1$.

\subsubsection{Derivative discontinuity}\label{sec:DD}
Beyond the potential $v_{xc}$, we test the self-energies through the derivative discontinuity of Eq.~(\ref{Eqn:DDexact}).
We calculate it as a correction to the KS gap computed with the same self-energy that generates the SS potential.
We treat this correction at first order in $\Sigma_{xc}-v_{xc}$ \cite{ShamSchluter83,Godby86,Godby88,NiquetGonze04,Gruning06,KlimesKresse14}. This yields the following derivative discontinuity \cite{Perdew85,HellgrenGross12}:
\begin{align}
\Delta_{xc}^{\text{SS}}&=E_g^{\text{SS}}-E_g^{\text{KS}}\nonumber\\
&=\langle a|\Sigma_{xc}(\epsilon_a)-v_{xc}|a\rangle-\langle b|\Sigma_{xc}(\epsilon_b)-v_{xc}|b\rangle,\label{Eqn:DDfirst}
\end{align}
where $v_{xc}$ is the SS potential consistent with the $\Sigma_{xc}$ and

\begin{equation}
E_g^{\text{SS}}=[\epsilon_a+\langle a|\Sigma_{xc}(\epsilon_a)-v_{xc}|a\rangle]-[\epsilon_b+\langle b|\Sigma_{xc}(\epsilon_b)-v_{xc}|b\rangle]
\label{Eqn:EgSS}
\end{equation}
is the fundamental gap at first order in $\Sigma_{xc}-v_{xc}$. This is consistent with the linearized SS equation, which is also first order in $\Sigma_{xc}-v_{xc}$.
On the dimer the exchange self-energy coincides with the exchange potential, $\Sigma_x=v_x$, so that only $\Sigma_c-v_c$ contributes. Eq.~(\ref{Eqn:DDfirst}) can also be evaluated with a static self-energy, frozen at $\omega_0$ both in the SS equation and in the correction to the KS gap,
\begin{equation}
\Delta_{xc}^{\text{SS}}(\omega_0)=\langle a|\Sigma_{xc}(\omega_0)-v_{xc}|a\rangle-\langle b|\Sigma_{xc}(\omega_0)-v_{xc}|b\rangle,
\label{Eqn:DDstatic}
\end{equation}
where $v_{xc}$ is now the SS potential of the static self-energy (see Appendix~\ref{app:DD}). Among the static choices of $\omega_0$ we consider only the KS mid-gap, $\omega_0=\vS$: it treats the occupied and unoccupied states on the same footing,
it does not depend on $\vS$ and, by Eq.~(\ref{Eqn:w0}), it gives the smallest static $\Delta v_c$, which at second order in $U$ is the closest to the exact one (see Appendix~\ref{app:dimerSS}).

\subsubsection{Slopes of $E(N)$}\label{sec:poles}
We also test the self-energies through the slopes of $E(N)$ (see Sec.~\ref{sec:exact}). To this end we solve the Dyson equation $G^{1p}=G_{\text{KS}}+G_{\text{KS}}(\Sigma_{xc}-v_{xc})G^{1p}$ with the exact $G_{\text{KS}}$ and $v_{xc}$ (see Appendix~\ref{app:DD}).
Its highest removal and lowest addition poles give $-I$ and $-A$, respectively.
Both the (3,1)-MCDE and the G$_0$W$_0$ self-energies are obtained from $G_{\text{KS}}$: the G$_0$W$_0$ one is the standard one, with both $G$ and $W$ built on $G_{\text{KS}}$, and the (3,1)-MCDE one has KS energies in its 3p poles. We also use one-shot HF energies, $\epsilon_p+\langle p|\Sigma_x-v_{xc}|p\rangle$, in the 3p poles of the (3,1)-MCDE, which at the symmetric point gives its original HF-based form \footnote{At the symmetric point the KS orbitals coincide with the HF ones by symmetry and, since $\Sigma_x=v_x$ on the dimer and $v_c$ is the same on both sites, $\Sigma_x-v_{xc}=-v_c$ is a constant; the first-order (one-shot) HF energies are therefore exact, i.e., equal to the self-consistent HF eigenvalues.}, exact for the symmetric dimer \cite{Riva23}.
Since we do not compute total energies at fractional $N$, we study $E(N)$ only through its slopes: for each method we draw the change of the total energy from $N=1$ to $N=2$ and from $N=2$ to $N=3$ as straight lines through the exact $E_2$,
with slopes $-I$ and $-A$ given by the poles of its $G^{1p}$, and compare them with the exact $E_1$ and $E_3$, through which the exact lines pass (see Appendix~\ref{app:DD}). The piecewise linearity itself is therefore not tested.

\section{Results and discussion\label{Illustration}}
In this section we compare the quantities defined in Sec.~\ref{sec:model}, obtained with the (3,1)-MCDE and G$_0$W$_0$ self-energies, with the exact ones.
We call dynamic the frequency-dependent self-energy and static the self-energy frozen at $\omega_0$. In the captions of the figures MCDE stands for the (3,1)-MCDE.

\subsection{SS potential from the (3,1)-MCDE self-energy}\label{sec:vcres}
In the following we compare the correlation potential $\Delta v_c$ obtained from the SS equation with the exact one.

\subsubsection{Comparison with the exact $\Delta v_c$ and with G$_0$W$_0$}
\begin{figure}[!t]
\centering
\includegraphics[width=\columnwidth]{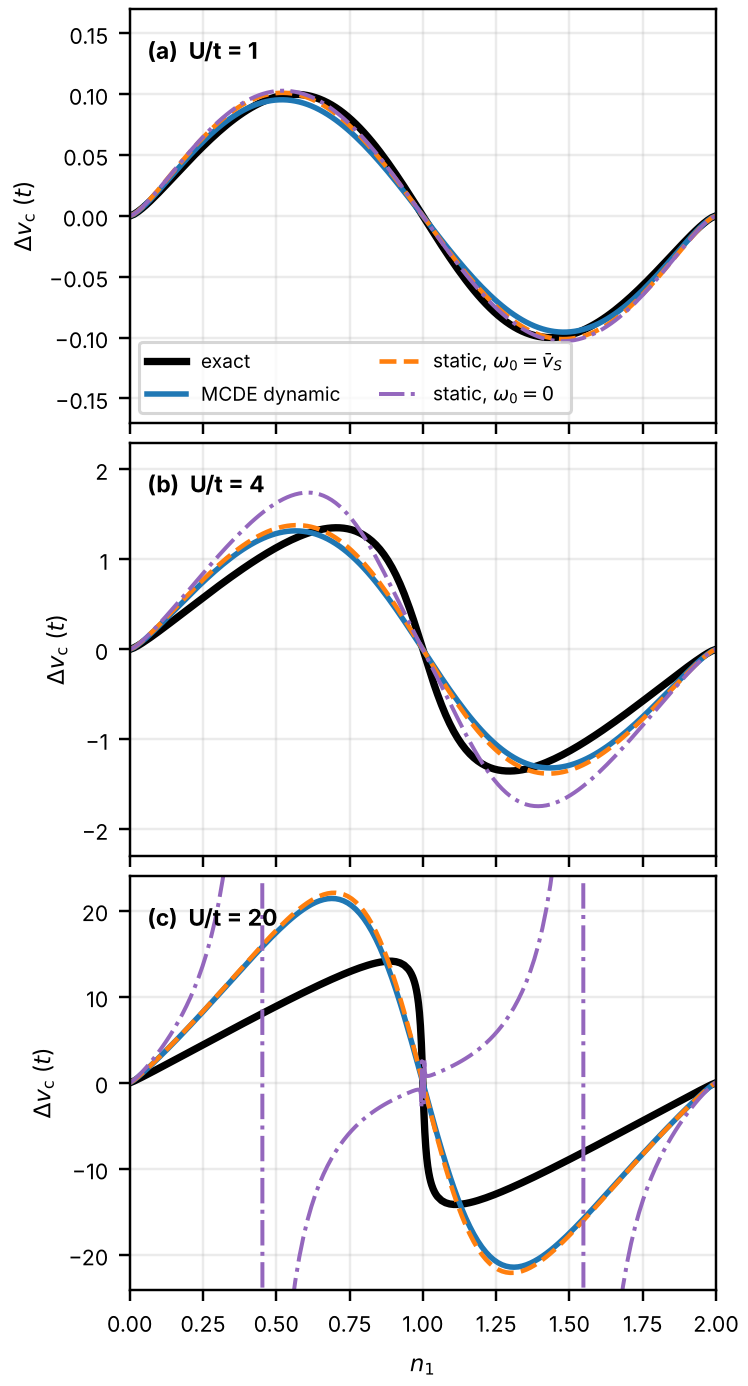}
\caption{Correlation potential $\Delta v_c$ as a function of $n_1$ for $U/t=1$ (a), $4$ (b) and $20$ (c): exact (black, solid), and from the SS equation with the (3,1)-MCDE self-energy,
dynamic (blue, solid) and static with $\omega_0=\vS$ (orange, dashed) and $\omega_0=0$ (purple, dash-dotted).}
\label{fig:vxc}
\end{figure}
In Fig.~\ref{fig:vxc} we report $\Delta v_c$ as a function of $n_1$ for three interaction strengths, obtained with the dynamic (3,1)-MCDE self-energy and with the static one at
$\omega_0=\vS$ (KS mid-gap) and $\omega_0=0$.
At $U/t=1$ all the potentials are close to the exact one [see Fig.~\ref{fig:vxc}(a)].
With the dynamic self-energy the error starts at third order in $U$ \footnote{The (3,1)-MCDE self-energy is exact up to second order in the interaction \cite{Riva23,Riva24}; inserted in the linearized SS equation, it therefore gives a correlation potential that is exact up to second order in $U$, so that its error starts at third order.}. For weak interaction the exact potential behaves as
$\Delta v_c=-c\,U^{2}s^{3}\Delta n/t$ with $c=5/32$ \cite{Carrascal15}. The SS potentials have the same form: the dynamic (3,1)-MCDE gives the exact $c=5/32$, and the static mid-gap one gives $c=1/6$
(see Appendix~\ref{app:dimerSS}).
At $U/t=4$ [see Fig.~\ref{fig:vxc}(b)] the dynamic and the static mid-gap self-energies give the right shape and sign, but the exact potential decreases more sharply near $n_1\simeq1$.
At $U/t=20$ [see Fig.~\ref{fig:vxc}(c)] they give a smooth potential, about twice the exact one for $n_1\lesssim0.7$, and miss the step of the exact potential at $n_1=1$.
The static mid-gap self-energy gives almost the same potential as the dynamic one for all $U$. The choice $\omega_0=0$ is close to the others only at $U/t=1$.
At $U/t=4$ it overestimates $\Delta v_c$, and at $U/t=20$ it diverges near $n_1\approx0.44$ and changes sign, where $\Omega_{\text{eff}}$ vanishes (see Sec.~\ref{sec:solutions}).

\begin{figure}[!t]
\centering
\includegraphics[width=0.94\columnwidth]{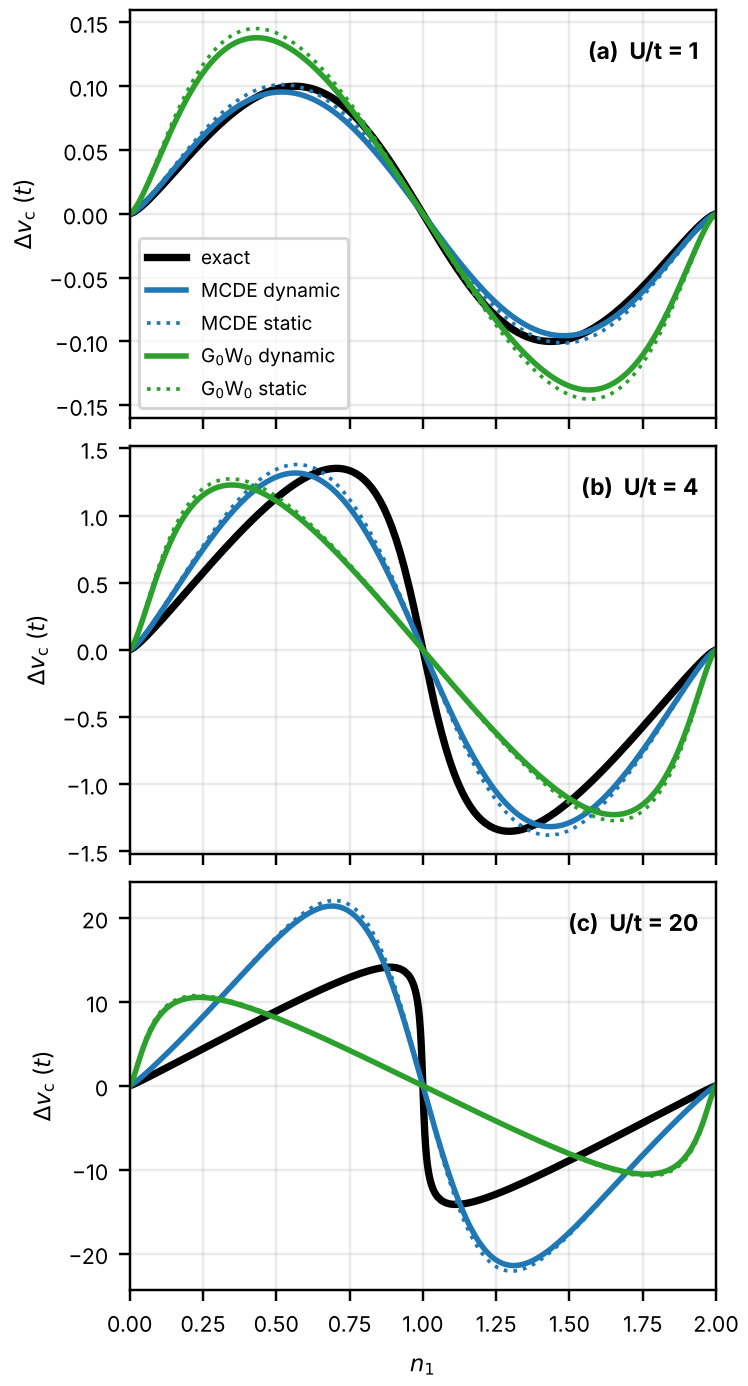}
\caption{Correlation potential $\Delta v_c$ as a function of $n_1$ for $U/t=1$ (a), $4$ (b) and $20$ (c): exact (black, solid), and from the SS equation with the (3,1)-MCDE (blue) and the G$_0$W$_0$ (green)
self-energies, dynamic (solid) and static with $\omega_0=\vS$ (dotted).}
\label{fig:vcgw}
\end{figure}
In Fig.~\ref{fig:vcgw} we compare $\Delta v_c$ obtained with the (3,1)-MCDE and with the G$_0$W$_0$ self-energies, both dynamic and static at the KS mid-gap.
For weak and moderate interaction the (3,1)-MCDE gives a potential that is closer to the exact one than G$_0$W$_0$ over most of the density range [see Fig.~\ref{fig:vcgw}(a) and (b)]. At $U/t=20$ both potentials are far from the exact one [see Fig.~\ref{fig:vcgw}(c)]: the (3,1)-MCDE is still closer at low density ($n_1\lesssim0.3$) and for $n_1\gtrsim0.75$,
while G$_0$W$_0$ is closer at intermediate densities.
For G$_0$W$_0$, too, the static and dynamic results are very close (dotted and solid lines). The difference between the two self-energies therefore does not come from the frequency dependence but from the diagrams they contain. For example, at second order in $U$ the (3,1)-MCDE gives the exact $\Delta v_c$, whereas G$_0$W$_0$ gives twice the exact value ($c=5/16$ against $5/32$, see Appendix~\ref{app:dimerSS}).

\begin{figure}[!t]
\centering
\includegraphics[width=\columnwidth]{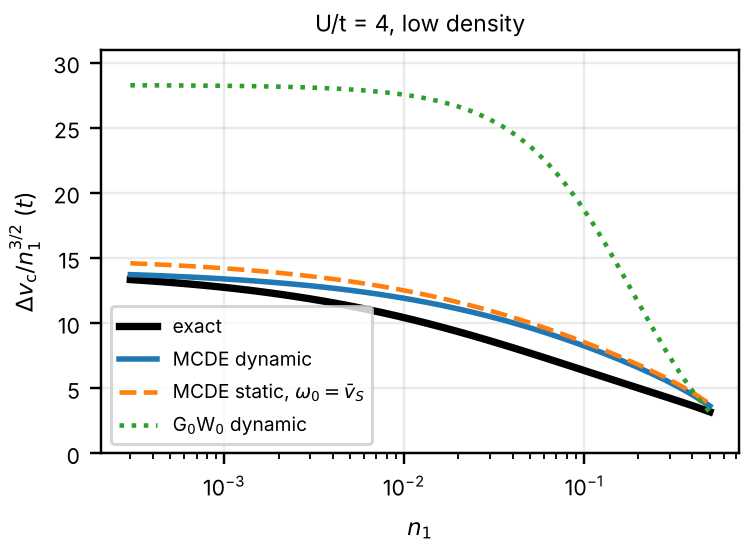}
\caption{$\Delta v_c/n_1^{3/2}$ as a function of $n_1$ at $U/t=4$: exact (black, solid), and from the SS equation with the (3,1)-MCDE self-energy, dynamic (blue, solid) and static with $\omega_0=\vS$ (orange, dashed), and with the dynamic G$_0$W$_0$ self-energy (green, dotted).}
\label{fig:asym}
\end{figure}
In Fig.~\ref{fig:asym} we report $\Delta v_c/n_1^{3/2}$ at $U/t=4$ to study the low-density limit.
At low density the potential approaches its second-order form even at finite $U$, $\Delta v_c\simeq2^{5/2}c\,U^{2}n_1^{3/2}/t$,
with the exact and MCDE coefficients $c$ given above and $c=5/16$ for G$_0$W$_0$ (see Appendix~\ref{app:dimerSS}).
All the curves therefore tend to a constant: the dynamic (3,1)-MCDE tends to the exact one, the static mid-gap one to a value about $7\%$ too large, and G$_0$W$_0$ to twice the exact one.

\subsubsection{Choice of $\omega_0$ in the static self-energy}\label{sec:staticres}
\begin{figure}[!t]
\centering
\includegraphics[width=\columnwidth]{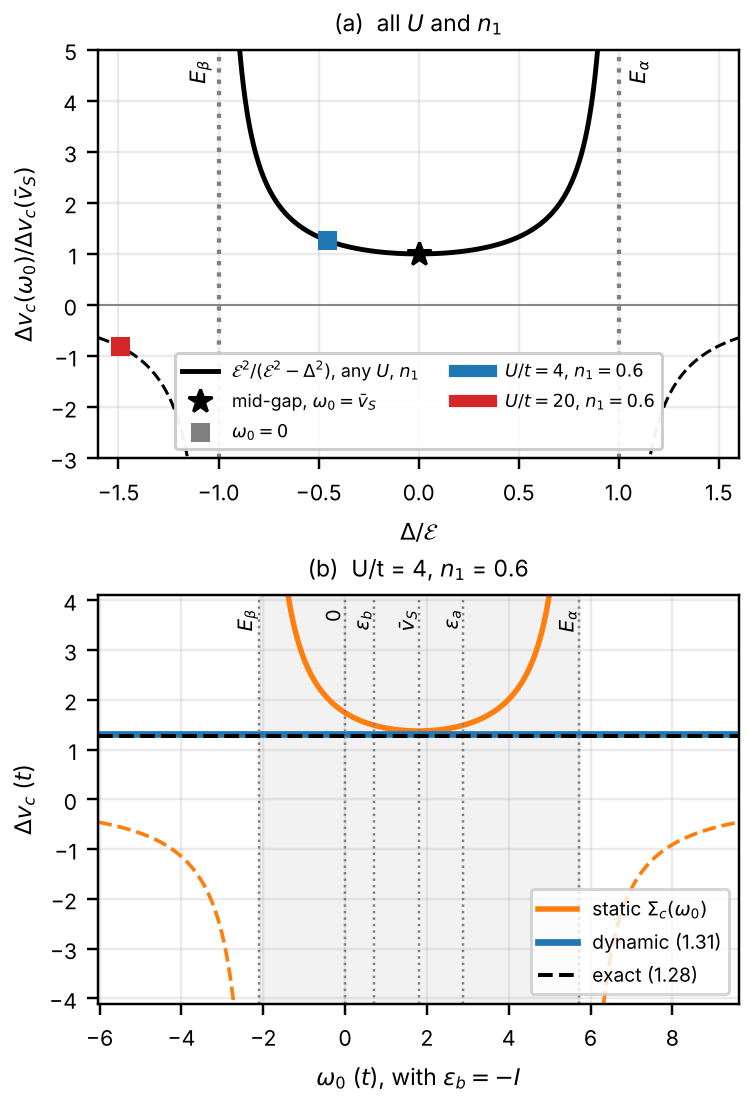}
\caption{(a) Ratio $\Delta v_c(\omega_0)/\Delta v_c(\vS)$ of Eq.~(\ref{Eqn:w0}) as a function of $\Delta/\mathcal E$ (black, solid for $E_\beta<\omega_0<E_\alpha$ and dashed outside);
symbols: mid-gap (star) and $\omega_0=0$ (squares) for $U/t=4$ (blue) and $20$ (red), with $n_1=0.6$.
(b) Static $\Delta v_c(\omega_0)$ (orange, solid for $E_\beta<\omega_0<E_\alpha$ and dashed outside) for $U/t=4$ and $n_1=0.6$, with the values obtained with the dynamic self-energy (blue, solid) and the exact one (black, dashed); grey area: $E_\beta<\omega_0<E_\alpha$.}
\label{fig:w0}
\end{figure}
In this section we study how the static $\Delta v_c$ depends on $\omega_0$. In Fig.~\ref{fig:w0}(a) we report the ratio $\Delta v_c(\omega_0)/\Delta v_c(\vS)=\mathcal E^{2}/(\mathcal E^{2}-\Delta^{2})$ of Eq.~(\ref{Eqn:w0}),
which depends only on $\Delta/\mathcal E$, and in Fig.~\ref{fig:w0}(b) the static $\Delta v_c(\omega_0)$ for $U/t=4$ and $n_1=0.6$.

The ratio has its minimum, $1$, at the mid-gap. It grows with $|\Delta|$, diverges when $\omega_0$ reaches a 3p energy, $E_\beta$ or $E_\alpha$, and changes sign beyond.
Every $\omega_0$ between the two poles, $E_\beta<\omega_0<E_\alpha$, other than the mid-gap, therefore gives a larger $\Delta v_c$.

For $U/t=4$ and $n_1=0.6$ [see Fig.~\ref{fig:w0}(b)] the mid-gap value is close to the dynamic and exact ones, and moving $\omega_0$ away from the mid-gap only makes it worse.
In general, whenever the mid-gap value already overestimates the exact $\Delta v_c$, no other $\omega_0$ between the two poles can improve it.

\subsection{Self-consistency}\label{sec:scfres}
So far we have solved the SS equation with the self-energy obtained from the exact KS Green's function. In this section we investigate the effect of self-consistency, i.e., we solve the SS and KS equations self-consistently as described in Sec.~\ref{sec:SCF}. This is the situation of a practical calculation, in which the exact $G_{\text{KS}}$ is not known. We check whether the self-consistent density is close to the exact one and whether it is more accurate than the one-shot density, i.e., the density obtained when the SS potential computed from the exact $G_{\text{KS}}$ is used once in the KS equation.

\begin{figure}[!t]
\centering
\includegraphics[width=\columnwidth]{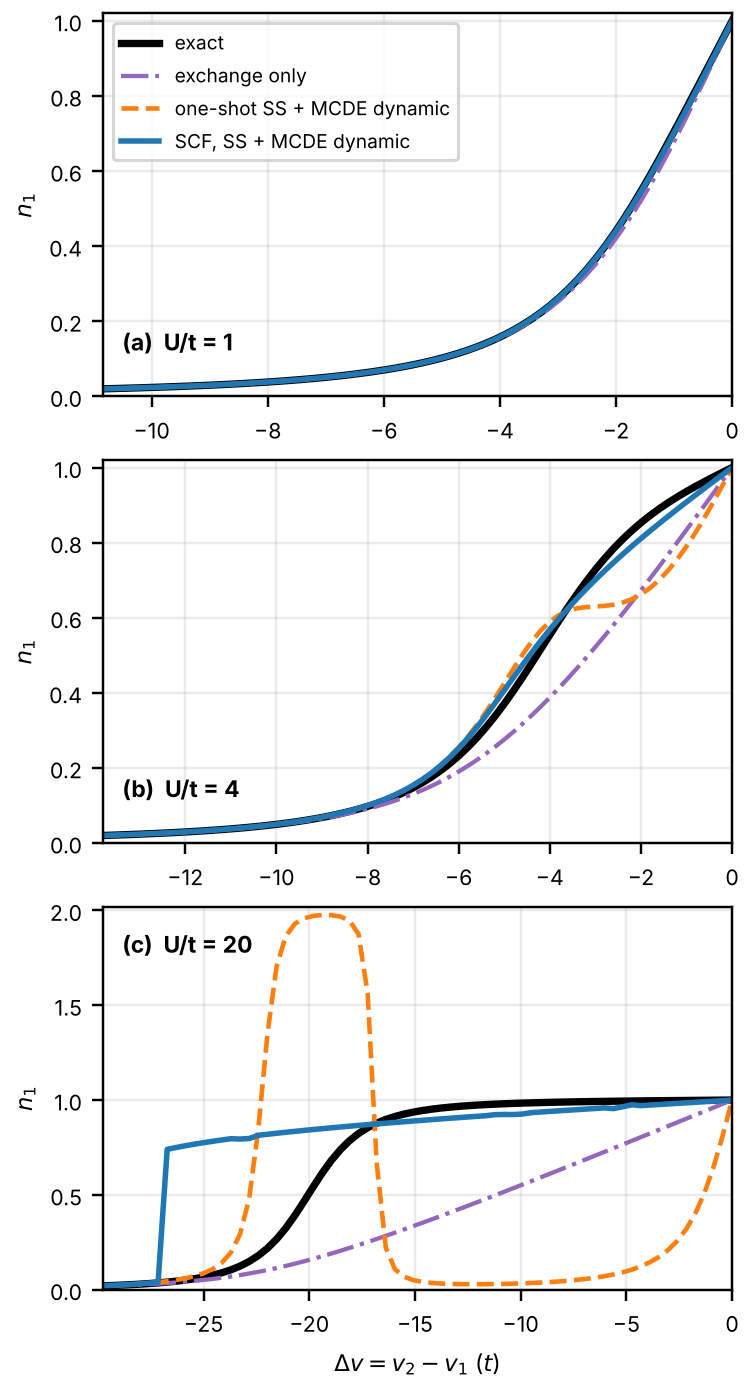}
\caption{Density $n_1$ as a function of $\Delta v$ for $U/t=1$ (a), $4$ (b) and $20$ (c): exact (black, solid), self-consistent SS with the exchange self-energy only (exact exchange; purple, dash-dotted), one-shot density, from the SS potential with the dynamic (3,1)-MCDE self-energy obtained from the
exact $G_{\text{KS}}$ (orange, dashed), and self-consistent SS with the dynamic (3,1)-MCDE self-energy (blue, solid).}
\label{fig:scf}
\end{figure}
In Fig.~\ref{fig:scf} we report $n_1$ as a function of the external potential $\Delta v$ for three interaction strengths. We compare the exact density with three densities obtained from the SS equation.
The first uses the exchange self-energy only (exact exchange) and is solved self-consistently. The second uses the dynamic (3,1)-MCDE self-energy obtained from the exact $G_{\text{KS}}$, whose SS potential is used once in the KS equation (one-shot density).
The third uses the dynamic (3,1)-MCDE self-energy and is solved self-consistently, starting from the Hartree Green's function $G_H$.
We also solved the self-consistent SS equation with the static (3,1)-MCDE self-energy with $\omega_0=\vS$. The resulting density is very similar to the dynamic one at all $U$, so for readability we do not show it in Fig.~\ref{fig:scf}.

At $U/t=1$ [see Fig.~\ref{fig:scf}(a)] all the densities are close to the exact one.
At $U/t=4$ [see Fig.~\ref{fig:scf}(b)] the self-consistent (3,1)-MCDE density is close to the exact one and closer than the exact-exchange density,
whereas the one-shot density is much worse for $-4\lesssim\Delta v\le0$.
At $U/t=20$ [see Fig.~\ref{fig:scf}(c)] the approximate densities are poor over most of the range. The self-consistent (3,1)-MCDE density is almost independent of $\Delta v$ and jumps near $\Delta v\simeq-27$.
Although poor, it is on average the most accurate, except between the jump and $\Delta v\simeq-20$, where the exact-exchange density is closer.
The one-shot density moves almost both electrons to site 1 for $-22.5\lesssim\Delta v\lesssim-17.5$ and almost entirely to site 2 for $-17\lesssim\Delta v\lesssim-4$,
because the SS correlation potential is too large for $n_1\lesssim0.87$ and too small closer to the symmetric point [see Fig.~\ref{fig:vxc}(c)].
Self-consistency therefore improves the density at $U/t=4$ and over most of the range at $U/t=20$.

\begin{figure}[!t]
\centering
\includegraphics[width=\columnwidth]{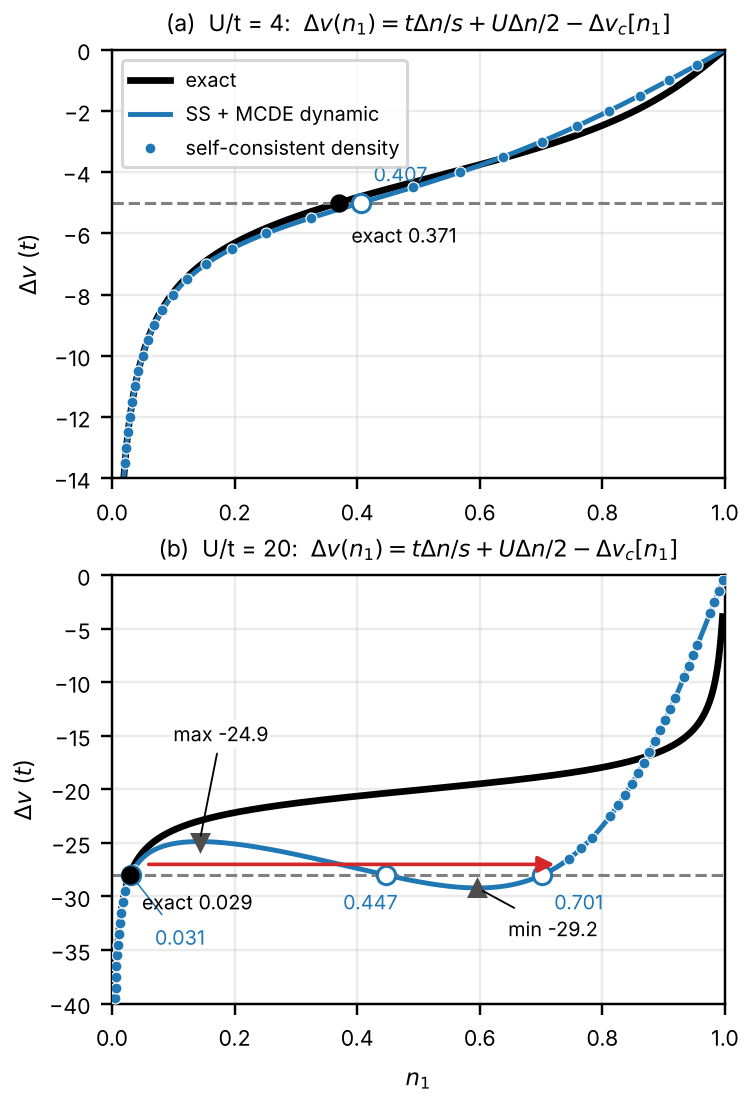}
\caption{External potential $\Delta v$ as a function of $n_1$, from Eq.~(\ref{Eqn:scffix}), for $U/t=4$ (a) and $20$ (b): exact (black, solid) and with the dynamic (3,1)-MCDE SS potential (blue, solid). Blue dots: densities reached by the self-consistent cycle. Grey, dashed: $\Delta v=-5$ (a) and $-28$ (b), with the SS densities (open circles) and the exact density (black dot) at that $\Delta v$. In (b), the triangles mark the local maximum and minimum of the SS curve and the red arrow the jump of the self-consistent density.}
\label{fig:map}
\end{figure}
To understand the behaviour of the self-consistent density at $U/t=20$, in Fig.~\ref{fig:map} we plot the right-hand side of Eq.~(\ref{Eqn:scffix}) as a function of $n_1$, i.e., the external potential $\Delta v$ for which $n_1$ is a self-consistent density. For a given $\Delta v$, the self-consistent densities are the values of $n_1$ at the crossings of the curve with a horizontal line at $\Delta v$. If the curve increases with $n_1$, there is a single crossing and the self-consistent density is unique. This is the case for the exact curve and, at $U/t=4$, for the SS curve [see Fig.~\ref{fig:map}(a)].
At $U/t=20$, instead, the SS curve has a local maximum ($\Delta v=-24.9$ at $n_1=0.14$) and a local minimum ($\Delta v=-29.2$ at $n_1=0.60$), and it decreases in between [see Fig.~\ref{fig:map}(b)]. This comes from the correlation term $-\Delta v_c^{\text{SS}}[n_1]$ in Eq.~(\ref{Eqn:scffix}). The other two terms in Eq.~(\ref{Eqn:scffix}) increase with $n_1$, but the SS correlation potential, about twice the exact one [see Fig.~\ref{fig:vxc}(c)], grows so fast between $n_1=0.14$ and $0.60$ that the sum decreases. In our calculations the SS curve stops being monotonic for $U/t\gtrsim12$ (not shown).
As a consequence, for $-29.2<\Delta v<-24.9$ there are three self-consistent densities. For example, for $\Delta v=-28$ they are $0.031$, $0.447$ and $0.701$, while the exact density is $0.029$. The exact curve $\Delta v(n_1)$ is monotonic, so that the exact map between $\Delta v$ and $n_1$ is one-to-one, as required by the Hohenberg-Kohn theorem \cite{HK64}. The approximate SS potential instead gives a curve $\Delta v(n_1)$ that cannot be inverted for $U/t\gtrsim12$, i.e., it does not fulfil the one-to-one map of the Hohenberg-Kohn theorem.
The blue dots in Fig.~\ref{fig:map}(b) show the density reached by the self-consistent cycle, started from the Hartree density, for each $\Delta v$. For $\Delta v\lesssim-27$ the cycle reaches the lowest of the three densities, which is close to the exact one. For $-27\lesssim\Delta v<-24.9$ it reaches the highest one. This is the jump in Fig.~\ref{fig:scf}(c) [see the red arrow in Fig.~\ref{fig:map}(b)]. For $\Delta v>-24.9$ the curve has a single crossing, at $n_1>0.60$, so the self-consistent density is unique but far from the exact one. Since the curve is very steep for $n_1>0.60$, $n_1$ changes little with $\Delta v$, as in Fig.~\ref{fig:scf}(c).

\subsection{Derivative discontinuity}\label{sec:ddres}
In this section we compare the derivative discontinuity, obtained as described in Sec.~\ref{sec:DD}, with the exact one.
\begin{figure}[!t]
\centering
\includegraphics[width=\columnwidth]{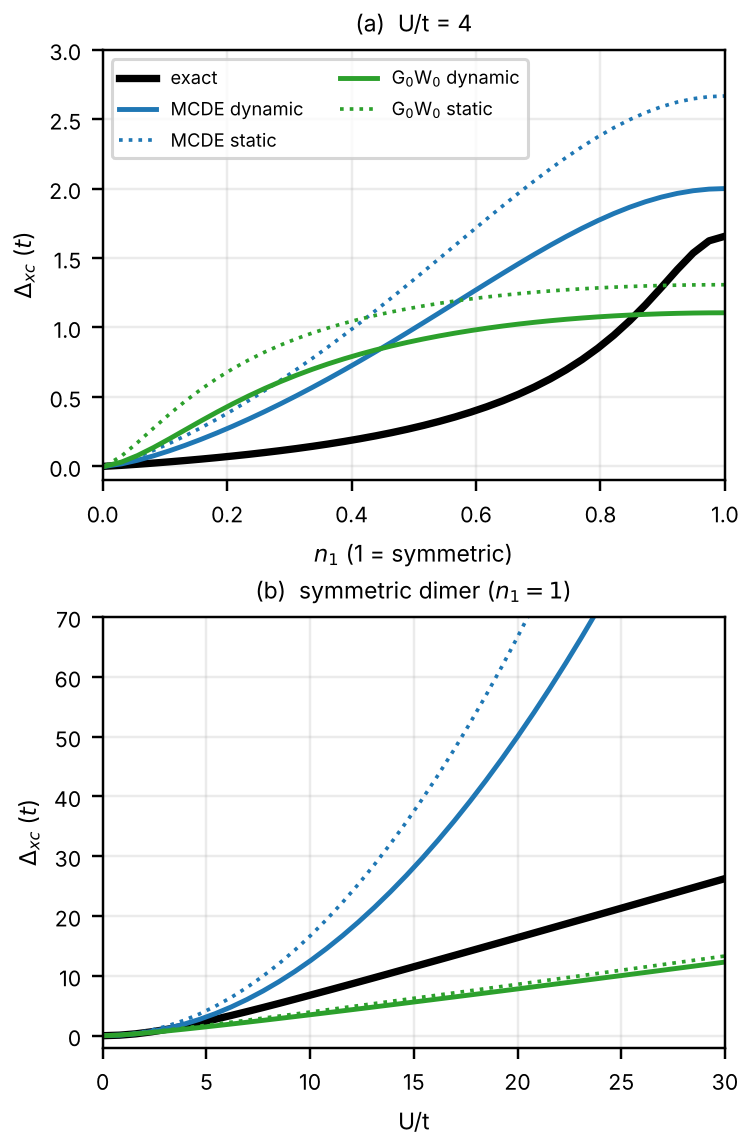}
\caption{Derivative discontinuity $\Delta_{xc}$ for the (3,1)-MCDE (blue) and the G$_0$W$_0$ (green) self-energies, dynamic (solid) and static (dotted), and exact (black, solid):
(a) as a function of $n_1$ for $U/t=4$; (b) at the symmetric point as a function of $U/t$.}
\label{fig:dd}
\end{figure}
In Fig.~\ref{fig:dd} we report $\Delta_{xc}^{\text{SS}}$ of Sec.~\ref{sec:DD}, with the dynamic and static self-energies obtained from the exact $G_{\text{KS}}$, as a function of $n_1$ at $U/t=4$ (a) and at the symmetric point as a function of $U/t$ (b).
We compare the (3,1)-MCDE with the G$_0$W$_0$ self-energy, both dynamic or both static. At $U/t=4$ [see Fig.~\ref{fig:dd}(a)] both overestimate $\Delta_{xc}$ for $n_1\lesssim0.85$. With the dynamic self-energies the (3,1)-MCDE is closer to the exact $\Delta_{xc}$ than G$_0$W$_0$
at low density and near the symmetric point, where it is about $20\%$ too large, while G$_0$W$_0$ is about $33\%$ too small. With the static self-energies the (3,1)-MCDE is worse than G$_0$W$_0$, except at low density.
At the symmetric point [see Fig.~\ref{fig:dd}(b)] both self-energies are accurate for weak interaction. For stronger interaction the (3,1)-MCDE overestimates $\Delta_{xc}$, more with the static than with the dynamic self-energy,
and G$_0$W$_0$ underestimates it. With the dynamic self-energies the (3,1)-MCDE remains closer to the exact $\Delta_{xc}$ than G$_0$W$_0$ up to $U/t\simeq6$.

\begin{figure}[!t]
\centering
\includegraphics[width=\columnwidth]{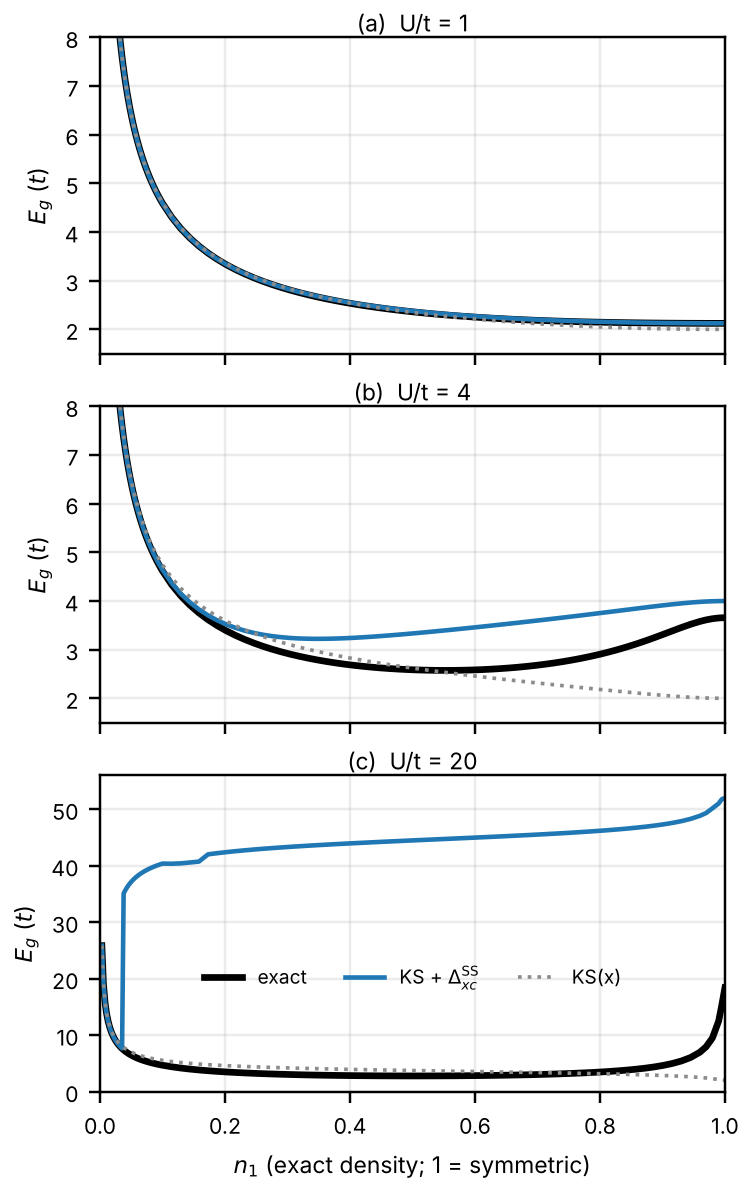}
\caption{Fundamental gap as a function of the exact density $n_1$ for $U/t=1$ (a), $4$ (b) and $20$ (c): exact (black, solid); KS gap of the self-consistent SS system plus $\Delta_{xc}^{\text{SS}}$ (blue, solid); KS gap of the self-consistent SS system with exchange only (gray, dotted).}
\label{fig:gapscf}
\end{figure}
In Fig.~\ref{fig:gapscf} we report the fundamental gap as a function of $n_1$. For a given $\Delta v$ we solve Eq.~(\ref{Eqn:scffix}) with the dynamic (3,1)-MCDE self-energy (see Sec.~\ref{sec:scfres}),
which gives a KS system with gap $\epsilon_a-\epsilon_b=2t/s$. On this KS system we evaluate $\Delta_{xc}^{\text{SS}}$, and we calculate the fundamental gap from $E_g=E_g^{\text{KS}}+\Delta_{xc}^{\text{SS}}$.
Each point corresponds to one $\Delta v$, which we label by the density $n_1$ of the exact dimer for that $\Delta v$, as in Fig.~\ref{fig:dd}(a).

For weak interaction the gaps agree with the exact one at all densities. At $U/t=4$ they are close to the exact one at low density and at the symmetric point, but too large in between.
They hardly differ from those computed with the exact $G_{\text{KS}}$ and the same $\Delta_{xc}$ (not shown), so the error comes from the derivative discontinuity and not from the self-consistent density.
With exchange only, the gap reduces to the KS gap, since $\Sigma_x=v_x$ on the dimer and hence $\Delta_x=0$. It is too small, increasingly so towards the symmetric point, except at low density, where $\Delta_{xc}$ is small. At $U/t=20$ the gap is far too large, except at very low density ($n_1\lesssim0.04$), where the self-consistent density is close to the exact one.

\subsection{Slopes of $E(N)$}\label{sec:gapres}
\begin{figure}[!t]
\centering
\includegraphics[width=\columnwidth]{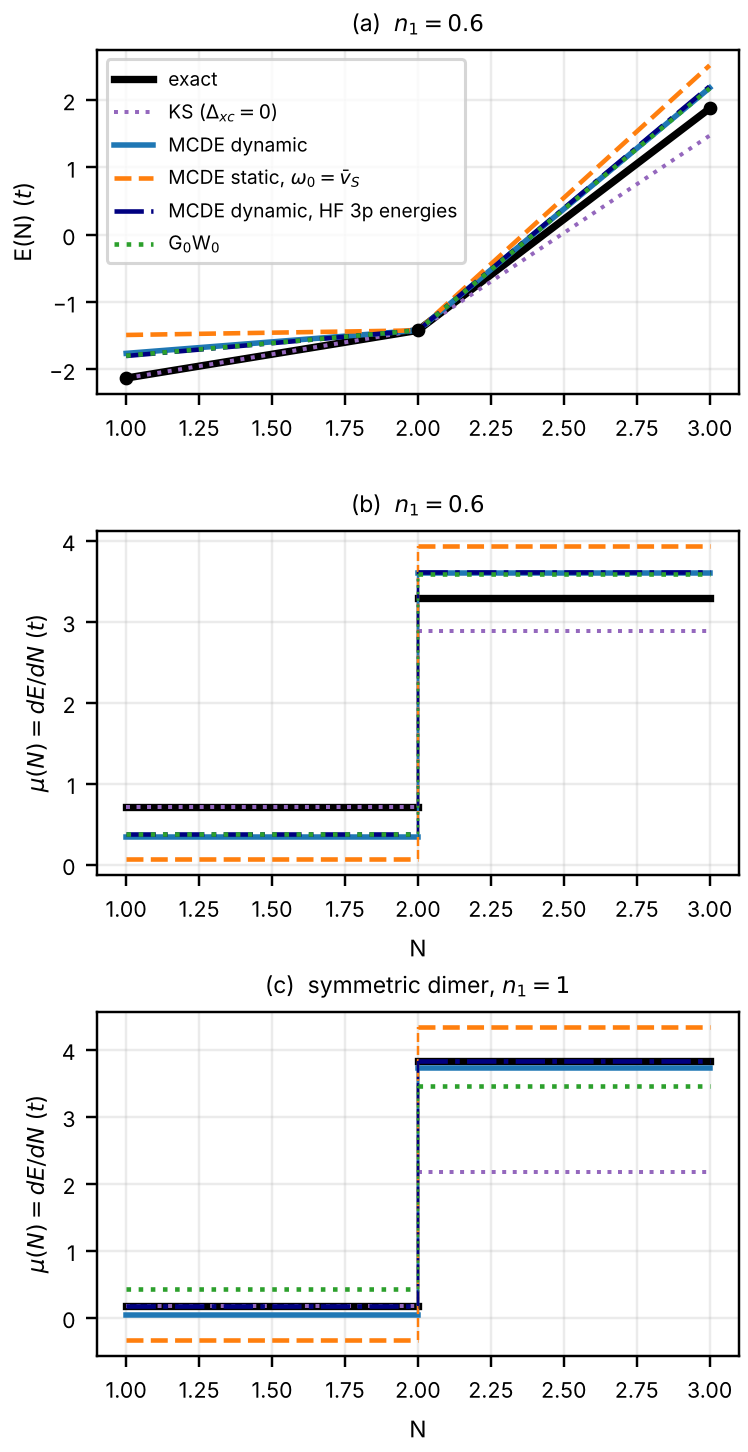}
\caption{$E(N)$ (a) and $\mu(N)=dE/dN$ (b) for $U/t=4$ and $n_1=0.6$, and $\mu(N)$ at the symmetric point (c), with slopes $-I$ and $-A$ from the poles of $G^{1p}$: exact (black, solid), KS (purple, dotted),
(3,1)-MCDE dynamic (blue, solid) and static with $\omega_0=\vS$ (orange, dashed), (3,1)-MCDE starting from one-shot HF energies in the 3p poles (dark blue, dash-dotted), and G$_0$W$_0$ (green, dotted). Dots: exact $E_1$, $E_2$, $E_3$.}
\label{fig:lin}
\end{figure}
In this section we compare the slopes of $E(N)$, obtained from the poles of $G^{1p}$ (see Sec.~\ref{sec:poles}), with the exact ones. This tests the self-energies independently of the SS potential.

In Fig.~\ref{fig:lin} we report $E(N)$ for $U/t=4$ and $n_1=0.6$ [see Fig.~\ref{fig:lin}(a)], and $\mu(N)$ for the same system [see Fig.~\ref{fig:lin}(b)] and for the symmetric dimer [see Fig.~\ref{fig:lin}(c)].
$E(N)$ has a kink at $N=2$, whose size is the gap $I-A$, i.e., the jump of $\mu$.
For $n_1=0.6$ the dynamic (3,1)-MCDE, with KS or HF energies in the 3p poles, and G$_0$W$_0$ give almost the same gap, which is too large. The static (3,1)-MCDE gives an even larger gap.
For the symmetric dimer the dynamic (3,1)-MCDE gives a gap close to the exact one, and gives the exact gap using HF energies in the 3p poles \cite{Riva23}. The remaining error of the (3,1)-MCDE at the symmetric point therefore comes from building it on $G_{\text{KS}}$, as required by the linearized SS equation, rather than on HF energies. The static one overestimates it and G$_0$W$_0$ underestimates it.
For both densities the KS gap is too small, since it misses the derivative discontinuity.

\section{Conclusions\label{Conclusions}}
We have solved the linearized SS equation analytically for the asymmetric Hubbard dimer with the (3,1)-MCDE self-energy, both from the exact $G_{\text{KS}}$ and self-consistently.
We have compared the resulting correlation potential, derivative discontinuity and fundamental gap with exact results and with G$_0$W$_0$.

The correlation potential reflects the quality of the self-energy. The dynamic (3,1)-MCDE potential is exact at second order in $U$, has the correct low-density behaviour and,
for weak and moderate interaction, is more accurate than the G$_0$W$_0$ potential. For strong interaction both the (3,1)-MCDE and G$_0$W$_0$ potentials are far from the exact potential.
One of our main results is that a static self-energy frozen at the KS mid-gap gives almost the same potential as the dynamic self-energy, whereas other choices of the frequency are less accurate.
For the potential, the frequency dependence of the self-energy can therefore be replaced by a well-chosen static self-energy.

Self-consistency improves the density with respect to the one-shot density, obtained from the SS potential computed with the exact $G_{\text{KS}}$. For strong interaction, however, the too large (3,1)-MCDE correlation potential
gives several self-consistent densities for the same external potential, and the self-consistent cycle can reach a density far from the exact density. This happens because the approximate SS potential does not fulfil the one-to-one map of the Hohenberg-Kohn theorem. Nothing in the SS equation guarantees this property for an approximate self-energy, so the possible non-uniqueness of the self-consistent solution should be kept in mind whenever the SS equation is used with an approximate self-energy.

The derivative discontinuity is more demanding than the potential: the (3,1)-MCDE yields a derivative discontinuity which is accurate only for weak interaction and requires the full frequency dependence of the self-energy.
Adding this derivative discontinuity to the KS gap gives a fundamental gap close to the exact gap for weak interaction, and too large for stronger interaction.
At the symmetric point the remaining error of the (3,1)-MCDE in the gap obtained from the Dyson equation comes from building it on the KS Green's function rather than on HF energies \cite{Riva23}.

These conclusions refer to the $N=2$ dimer, to the linearized SS equation with the exact $G_{\text{KS}}$ (except for the self-consistency test) and to the KS-based (3,1)-MCDE. The HF-based (3,1)-MCDE, the non-linear SS equation and larger clusters are natural extensions. Another extension is the study of the screened (3,1)-MCDE \cite{RomanielloBerger2026}, in which $\Sigma^{3p}$ is built with an RPAx-screened interaction. The dimer, where the HF-based (3,1)-MCDE is exact at the symmetric point and the KS-based (3,1)-MCDE fails at large $U$, is a stringent test for it.

\begin{acknowledgments}
This research was funded in whole by the French National Research Agency (ANR) under the project \href{https://doi.org/10.67599/ANR-26-CE29-1658}{https://doi.org/10.67599/ANR-26-CE29-1658}.
\end{acknowledgments}

\appendix

\section{Linearized SS equation: general expressions and the dimer}\label{app:dimerSS}
For a self-energy of the form of Eqs.~(\ref{Eqn:SS_static}) and (\ref{Eqn:SS_dyn}), the frequency integrals in Eq.~(\ref{Eqn:SS_lin}) can be done by residues.
With $f_p$ the occupation (1 or 0) of the KS spin-orbital $\phi_p$, the static KS response function is
\begin{equation}
\chi_{\text{KS}}(x_1,x_3;0)=\sum_{pq}\frac{f_p-f_q}{\epsilon_p-\epsilon_q}\,\phi_p(x_1)\phi^*_q(x_1)\phi_q(x_3)\phi^*_p(x_3),
\end{equation}
where only pairs with $f_p\neq f_q$ contribute, and Eq.~(\ref{Eqn:SS_lin}) becomes
\begin{align}
&\sum_{pq}\phi_p(x_1)\phi^*_q(x_1)\frac{f_p-f_q}{\epsilon_p-\epsilon_q}\langle p|v_{xc}|q\rangle\nonumber\\
&=\sum_{pq}\phi_p(x_1)\phi^*_q(x_1)\Big[\frac{f_p-f_q}{\epsilon_p-\epsilon_q}\Sigma_{0,pq}+\sum_\lambda\tilde A_{p\lambda}\tilde A^*_{q\lambda}\,J_{pq\lambda}\Big].
\label{Eqn:SSgeneral}
\end{align}
Here $\lambda$ runs over the addition poles $E_\alpha$ (above $\mu$) and the removal poles $E_\beta$ (below $\mu$) of $M(\omega)$. For an addition pole
\begin{equation}
J_{pq\alpha}=\begin{cases}
\dfrac{1}{(\epsilon_p-\epsilon_q)(\epsilon_p-E_\alpha)}, & f_p=1,\ f_q=0,\\[2mm]
\dfrac{1}{(\epsilon_q-\epsilon_p)(\epsilon_q-E_\alpha)}, & f_p=0,\ f_q=1,\\[2mm]
-\dfrac{1}{(\epsilon_p-E_\alpha)(\epsilon_q-E_\alpha)}, & f_p=f_q=1,\\[2mm]
0, & f_p=f_q=0,
\end{cases}
\label{Eqn:Jpql}
\end{equation}
and for a removal pole
\begin{equation}
J_{pq\beta}=\begin{cases}
\dfrac{1}{\epsilon_p-E_\beta}\Big[\frac{1}{\epsilon_p-\epsilon_q}-\frac{1}{E_\beta-\epsilon_q}\Big], & f_p=1,\ f_q=0,\\[2mm]
\dfrac{1}{\epsilon_q-E_\beta}\Big[\frac{1}{\epsilon_q-\epsilon_p}-\frac{1}{E_\beta-\epsilon_p}\Big], & f_p=0,\ f_q=1,\\[2mm]
\dfrac{1}{(E_\beta-\epsilon_p)(E_\beta-\epsilon_q)}, & f_p=f_q=0,\\[2mm]
0, & f_p=f_q=1.
\end{cases}
\label{Eqn:Jpqb}
\end{equation}
These expressions also hold for $p=q$, which gives $J_{pp\alpha}=-1/(\epsilon_p-E_\alpha)^2$ for an occupied $p$ and $J_{pp\beta}=1/(E_\beta-\epsilon_p)^2$ for an unoccupied $p$.
For a static self-energy $\Sigma_{xc}(\omega_0)$ the right-hand side of Eq.~(\ref{Eqn:SSgeneral}) reduces to $\sum_{pq}\phi_p(x_1)\phi^*_q(x_1)\frac{f_p-f_q}{\epsilon_p-\epsilon_q}\Sigma_{xc,pq}(\omega_0)$, so that the SS equation requires
$\langle p|v_{xc}|q\rangle=\langle p|\Sigma_{xc}(\omega_0)|q\rangle$ for the occupied-unoccupied pairs $(p,q)$ whose products $\phi_p\phi^*_q$ are linearly independent.

On the dimer there is a single occupied-unoccupied pair per spin, $(b,a)$, and Eq.~(\ref{Eqn:SSgeneral}) reduces to the expressions given below.
The KS system of the dimer is described, in the site basis, by the one-body Hamiltonian
\begin{equation}
h_S=\begin{pmatrix}v_{S,1}&-t\\-t&v_{S,2}\end{pmatrix}=\vS\,\openone+\begin{pmatrix}-\Delta v_s/2&-t\\-t&\Delta v_s/2\end{pmatrix},
\label{Eqn:hKS}
\end{equation}
with $\Delta v_s=v_{S,2}-v_{S,1}$. The mean potential $\vS$ only adds the same constant to both diagonal elements:
it shifts both eigenvalues by $\vS$ and leaves the eigenvectors, i.e., the orbitals, and hence the density unchanged. The eigenvalues are $\epsilon_{b,a}=\vS\mp\sqrt{t^2+\Delta v_s^2/4}=\vS\mp t/s$,
since $\Delta v_s=t\Delta n/s$ for the density $n_1$.

In the Hubbard model the density variables are the site occupations, and replacing $G\to G_{\text{KS}}$ at first order gives
\begin{align}
&\sum_{R'}\chi_{RR'}\,v_{xc,R'}=\mathcal R_R,\label{Eqn:SS}\\
&\mathcal R_R=-i\!\int\!\frac{d\omega}{2\pi}e^{i\omega\eta}\big[G_{\text{KS}}\Sigma_{xc}G_{\text{KS}}\big]_{RR},\nonumber
\end{align}
with $\chi_{RR'}$ the KS static response of the site occupations. With the KS orbitals in the site basis, $\phi_b=(\sqrt{n_1/2},\sqrt{n_2/2})$ and $\phi_a=(\sqrt{n_2/2},-\sqrt{n_1/2})$, the KS Green's function is
\begin{equation}
\label{Eqn:G11}G_{11}=\frac{n_1/2}{\omega-\epsilon_b}+\frac{n_2/2}{\omega-\epsilon_a},\;
G_{12}=\frac s2\Big[\frac{1}{\omega-\epsilon_b}-\frac{1}{\omega-\epsilon_a}\Big],
\end{equation}
and one finds, per spin, $\chi=-\kappa_\sigma\left(\begin{smallmatrix}1&-1\\-1&1\end{smallmatrix}\right)$ with $\kappa_\sigma=s^3/(4t)$. The matrix is singular (a uniform shift of $v_{xc}$
does not change the density), so that $\mathcal R_1+\mathcal R_2=0$ and $\Delta v_{xc}=\mathcal R_1/\kappa_\sigma$, with
\begin{equation}
\mathcal R_1=-i\!\int\!\frac{d\omega}{2\pi}\Big[G_{11}^{2}\Sigma_{11}+2G_{11}G_{12}\Sigma_{12}+G_{12}^{2}\Sigma_{22}\Big].
\label{Eqn:R1}
\end{equation}
For a frequency-independent $\Sigma$ this gives
\begin{equation}
\Delta v_{xc}=\Sigma_{22}-\Sigma_{11}+\frac{\Delta n}{s}\Sigma_{12},
\label{Eqn:static}
\end{equation}
the site-basis form of $\langle b|v_{xc}|a\rangle=\langle b|\Sigma_{xc}|a\rangle$.

For the (3,1)-MCDE self-energy of the dimer, $\Sigma_0=\Sigma_x$ and $M^{\text{MCDE}}(\omega)=\Sigma_c(\omega)$. The Green's function $G^{0,3p}$ is built with the KS energies and $\Sigma^{3p}$ with the KS orbitals.
$G^{3p}$ is diagonal in the two configurations $\beta$ and $\alpha$, so that $\tilde A_{p\lambda}$ reduces to the bare coupling $\bar v_{psrq}$, and
\begin{align}
\tilde A_\beta&=(-\gamma,-\xi),\quad \tilde A_\alpha=(-\xi,+\gamma),\nonumber\\
\gamma&=\frac{Us\,\Delta n}{4},\quad \xi=\frac{Us^{2}}{2},\nonumber\\
E_\beta&=2\epsilon_b-\epsilon_a+\Sigma^{3p}_{\beta\beta},\quad E_\alpha=2\epsilon_a-\epsilon_b+\Sigma^{3p}_{\alpha\alpha},\label{Eqn:Epoles}
\end{align}
with $\Sigma^{3p}_{\beta\beta}=-\Sigma^{3p}_{\alpha\alpha}=-U\Delta n^{2}/4$ from Eq.~(\ref{selfthird:eq}), which gives the poles of Eq.~(\ref{Eqn:calE}). They can be written as $E_\beta=\epsilon_b-\Omega_3$ and $E_\alpha=\epsilon_a+\Omega_3$, with
$\Omega_3=\epsilon_a-\epsilon_b+U\Delta n^{2}/4=\mathcal E-t/s$, which plays the role of the plasmon frequency $\Omega$ in the poles $\epsilon_b-\Omega$ and $\epsilon_a+\Omega$ of the one-shot G$_0$W$_0$ self-energy obtained from the KS system \cite{Hedin65,Romaniello09,Vanzini18,DiSabatino21,Orlando23,Goossaert26} (see below). In particular
$\Sigma_{c,ba}(\omega)=\gamma\xi\,[1/(\omega-E_\beta)-1/(\omega-E_\alpha)]$, and Eq.~(\ref{Eqn:static}) gives $\Delta v_c=-(2/s)\Sigma_{c,ba}(\omega_0)$, i.e.\ Eq.~(\ref{Eqn:w0}).
In Eq.~(\ref{Eqn:w0}) the mid-gap choice gives $\Omega_{\text{eff}}=\mathcal E$, which does not depend on $\vS$, and $\omega_0=0$ gives $\mathcal E-\vS^{2}/\mathcal E$, which
vanishes when $\vS=\mathcal E$, i.e., when $E_\beta=\vS-\mathcal E$ passes through zero. There $\Delta v_c$ diverges, and for $|\vS|>\mathcal E$ both $\Omega_{\text{eff}}$ and
$\Delta v_c$ change sign. At $U\to0$, $\Omega_{\text{eff}}\to3t/s$ for the mid-gap choice, which gives $c=1/6$. Since the mid-gap choice gives the smallest $\Delta v_c$, every other $\omega_0$ between the two poles overestimates the potential at second order.

With the full frequency dependence, Eq.~(\ref{Eqn:R1}) reduces to residues at the poles in the upper half plane ($\epsilon_b$ and $E_\beta$). Summing over the poles and the spin, with $D=\epsilon_a-\epsilon_b=2t/s$ the KS gap,
\begin{align}
\mathcal R_c&=\xi^{2}\Big[\frac{n_2}{(E_\beta-\epsilon_a)^{2}}-\frac{n_1}{(\epsilon_b-E_\alpha)^{2}}\Big]\nonumber\\
&\quad+2\gamma\xi s\Big[\frac{1}{(\epsilon_b-E_\alpha)D}\nonumber\\
&\qquad-\frac{1}{\epsilon_b-E_\beta}\Big(\frac1D+\frac{1}{E_\beta-\epsilon_a}\Big)\Big],
\label{Eqn:Rc}
\end{align}
and $\Delta v_c=\mathcal R_c/\kappa$ with $\kappa=2\kappa_\sigma=s^{3}/(2t)$. Each 3p energy contains the KS energies with net weight one, so every denominator in Eq.~(\ref{Eqn:Rc})
is independent of the constant of $v_{xc}$. For $U\to0$ the 3p poles reduce to $2\epsilon_b-\epsilon_a$ and $2\epsilon_a-\epsilon_b$, and Eq.~(\ref{Eqn:Rc}) gives
$\Delta v_c=-(5/32)\,U^{2}s^{3}\Delta n/t$. The same second-order form governs the low-density limit at finite $U$: for $n_1\to0$ the couplings $\gamma$ and $\xi$ vanish with $s$,
while the KS gap $2t/s$ diverges, so that the terms beyond second order in $U$ become negligible. With $s^{3}\simeq(2n_1)^{3/2}$ and $\Delta n\to-2$ this gives
$\Delta v_c\simeq2^{5/2}c\,U^{2}n_1^{3/2}/t$, with the second-order coefficient $c$ of each approximation: $5/32$ (exact and dynamic (3,1)-MCDE), $1/6$ (static mid-gap (3,1)-MCDE) and $5/16$ (G$_0$W$_0$).

For the G$_0$W$_0$ self-energy, with $g_R=\phi_b(R)\phi_a(R)$, the RPA screened interaction is
$W_{c,RR'}(\omega)=4U^{2}D\,g_Rg_{R'}/(\omega^{2}-\Omega^{2})$ with $\Omega^{2}=D^{2}+4UD\sum_R g_R^{2}$. The G$_0$W$_0$ correlation self-energy has the same pole form as the
(3,1)-MCDE one, with poles $E_{\rm rem}=\epsilon_b-\Omega$ and $E_{\rm add}=\epsilon_a+\Omega$ and amplitudes
\begin{equation}
\tilde A_{p\lambda}=\sqrt{\frac{2U^{2}D}{\Omega}}\sum_R\phi_p(R)\,\phi_{q_\lambda}(R)\,g_R ,
\end{equation}
with $q_{\rm rem}=b$ and $q_{\rm add}=a$,
so that the expressions above and those of Appendix~\ref{app:DD} apply. With the exact $G_{\text{KS}}$ the poles of $G^{1p}$ are the eigenvalues of the $4\times4$ matrix with one-particle
block $\epsilon_p\delta_{pq}+\langle p|\Sigma_x-v_{xc}|q\rangle$ (exact $v_{xc}$), couplings $\tilde A_{p\lambda}$ and diagonal block ${\text{diag}}(E_{\rm rem},E_{\rm add})$, which is
equivalent to the full Dyson equation.

\section{Derivative discontinuity and slopes of $E(N)$}\label{app:DD}
In Eq.~(\ref{Eqn:DDfirst}) everything is built on the KS orbitals and energies. A constant added to $v_{xc}$ shifts the KS energies and the poles of $\Sigma_c$ by the same amount and cancels in the difference, so that $\Delta_{xc}$ does not depend on it.
On the dimer $\Sigma_x=v_x$, so only correlation remains. The diagonal elements of the (3,1)-MCDE correlation self-energy are
\begin{align}
\Sigma_{c,bb}(\omega)&=\frac{\gamma^{2}}{\omega-E_\beta}+\frac{\xi^{2}}{\omega-E_\alpha},\nonumber\\
\Sigma_{c,aa}(\omega)&=\frac{\xi^{2}}{\omega-E_\beta}+\frac{\gamma^{2}}{\omega-E_\alpha}.\nonumber
\end{align}
With $\langle a|v_c|a\rangle-\langle b|v_c|b\rangle=(\Delta n/2)\Delta v_c$, Eq.~(\ref{Eqn:DDfirst}) gives
$\Delta_{xc}^{\text{SS}}=\Sigma_{c,aa}(\epsilon_a)-\Sigma_{c,bb}(\epsilon_b)-(\Delta n/2)\,\Delta v_c$. With the static self-energy, $\Delta_{xc}^{\text{SS}}(\vS)=\Sigma_{c,aa}(\vS)-\Sigma_{c,bb}(\vS)-(\Delta n/2)\,\Delta v_c^{\text{st}}$, with
$\Delta v_c^{\text{st}}$ the static mid-gap SS potential. 

For the poles of $G^{1p}$ the orbitals are the exact KS ones and the one-particle block contains $\epsilon_p\delta_{pq}+\langle p|\Sigma_x[G_{\text{KS}}]-v_{xc}|q\rangle$, with $\Sigma_x[G_{\text{KS}}]$ the exchange self-energy built from the exact KS Green's function and the exact $v_{xc}$.
In the 3p space we use either the KS energies, i.e., $\Sigma^{3p}$ built on $G_{\text{KS}}$, or the one-shot HF energies $\epsilon_p+\langle p|\Sigma_x[G_{\text{KS}}]-v_{xc}|p\rangle$.
At the symmetric point the latter are the self-consistent HF eigenvalues and the KS orbitals coincide with the HF ones by symmetry, so that this is the original
HF-based (3,1)-MCDE, which gives the exact removal and addition poles of the symmetric dimer \cite{Riva23}.
With one-shot HF energies the (3,1)-MCDE is built on $\epsilon_p+\mathcal V_{pp}$, with $\mathcal V=\Sigma_x-v_{xc}=-v_c$:
$H^{1p}_{pq}=\epsilon_p\delta_{pq}+\mathcal V_{pq}$, $E_\beta\to E_\beta+2\mathcal V_{bb}-\mathcal V_{aa}$ and $E_\alpha\to E_\alpha+2\mathcal V_{aa}-\mathcal V_{bb}$. A constant added to
$v_{xc}$ raises the KS energies and lowers $\mathcal V$ by the same amount, so the poles of $H_{\text{eff}}$ do not depend on it. With KS energies in the 3p poles, as in G$_0$W$_0$, they do, and we fix the constant by $\epsilon_b=-I$. The matrix $\mathcal V$ is computed with the exact $v_{xc}$.

For $E(N)$, with $1\le N\le3$, the exact $E(N)$ is piecewise linear, and by the Lehmann representation the highest removal and lowest addition poles of the exact $G^{1p}$ are
$E_2-E_1=-I$ and $E_3-E_2=-A$, the slopes of $E(N)$ on the two sides of $N=2$. For an approximate $G^{1p}$, with $I$ and $A$ given by its poles, we draw $E(N)=E_2-I(N-2)$ for $N\le2$ and
$E(N)=E_2-A(N-2)$ for $N\ge2$. This tests the slopes and the jump $I-A$ of $\mu$, not the linearity. Testing the SS potential itself would require extending the SS
equation and the (3,1)-MCDE to fractional $N$ (ensembles).

\section{Self-consistent cycle and numerical details}\label{app:SCF}
The cycle starts from the self-consistent Hartree system ($v_{xc}=0$). Only $G_{\text{KS}}$ is updated, and no Dyson equation for $G^{1p}$ is solved. The exchange potential $\Delta v_x=U\Delta n/2$ is exact, and the correlation potential is
$\Delta v_c^{\text{SS}}[n_1]=\mathcal R_c/\kappa$ of Eq.~(\ref{Eqn:Rc}) at the current density. At iteration $k$
\begin{align}
\Delta v_s^{(k)}&=\Delta v-\frac{U\Delta n^{(k)}}{2}+\Delta v_c^{\text{SS}}[n_1^{(k)}],\\
\Delta n^{(k+1)}&=\frac{\Delta v_s^{(k)}}{\sqrt{t^{2}+\big(\Delta v_s^{(k)}\big)^{2}/4}},
\end{align}
followed by linear mixing, whose parameter is halved whenever the residual grows. All quantities are computed from exact diagonalization of the 16-state Fock space, and the
analytical expressions were checked against the numerical integration of Eq.~(\ref{Eqn:R1}) (Wick rotation to $\omega=\vS+i\nu$) and against an independent implementation.


\begin{thebibliography}{99}
\bibitem{HK64} P. Hohenberg and W. Kohn, Phys. Rev. \textbf{136}, B864 (1964).
\bibitem{KS65} W. Kohn and L.~J. Sham, Phys. Rev. \textbf{140}, A1133 (1965).
\bibitem{Becke93} A.~D. Becke, J. Chem. Phys. \textbf{98}, 5648 (1993).
\bibitem{Becke14} A.~D. Becke, J. Chem. Phys. \textbf{140}, 18A301 (2014).
\bibitem{Hedin65} L. Hedin, Phys. Rev. \textbf{139}, A796 (1965).
\bibitem{Onida02} G. Onida, L. Reining, and A. Rubio, Rev. Mod. Phys. \textbf{74}, 601 (2002).
\bibitem{Golze19} D. Golze, M. Dvorak, and P. Rinke, Front. Chem. \textbf{7}, 377 (2019).
\bibitem{ShamSchluter83} L.~J. Sham and M. Schl\"uter, Phys. Rev. Lett. \textbf{51}, 1888 (1983).
\bibitem{Godby87} R.~W. Godby, M. Schl\"uter, and L.~J. Sham, Phys. Rev. B \textbf{36}, 6497 (1987).
\bibitem{SharpHorton53} R.~T. Sharp and G.~K. Horton, Phys. Rev. \textbf{90}, 317 (1953).
\bibitem{TalmanShadwick76} J.~D. Talman and W.~F. Shadwick, Phys. Rev. A \textbf{14}, 36 (1976).
\bibitem{KummelKronik08} S. K\"ummel and L. Kronik, Rev. Mod. Phys. \textbf{80}, 3 (2008).
\bibitem{Godby86} R.~W. Godby, M. Schl\"uter, and L.~J. Sham, Phys. Rev. Lett. \textbf{56}, 2415 (1986).
\bibitem{Casida95} M.~E. Casida, Phys. Rev. A \textbf{51}, 2005 (1995).
\bibitem{Gruning06} M. Gr\"uning, A. Marini, and A. Rubio, J. Chem. Phys. \textbf{124}, 154108 (2006).
\bibitem{HellgrenBarth07} M. Hellgren and U. von Barth, Phys. Rev. B \textbf{76}, 075107 (2007).
\bibitem{PPLB82} J.~P. Perdew, R.~G. Parr, M. Levy, and J.~L. Balduz, Phys. Rev. Lett. \textbf{49}, 1691 (1982).
\bibitem{PerdewLevy83} J.~P. Perdew and M. Levy, Phys. Rev. Lett. \textbf{51}, 1884 (1983).
\bibitem{MoriSanchez08} P. Mori-S\'anchez, A.~J. Cohen, and W. Yang, Phys. Rev. Lett. \textbf{100}, 146401 (2008).
\bibitem{Riva23} G. Riva, P. Romaniello, and J.~A. Berger, Phys. Rev. Lett. \textbf{131}, 216401 (2023).
\bibitem{Riva24} G. Riva, P. Romaniello, and J.~A. Berger, Phys. Rev. B \textbf{110}, 115140 (2024).
\bibitem{Riva25} G. Riva, T. Fischer, S. Paggi, J.~A. Berger, and P. Romaniello, Phys. Rev. B \textbf{111}, 195133 (2025).
\bibitem{Paggi25} S. Paggi, J.~A. Berger, and P. Romaniello, J. Chem. Phys. \textbf{163}, 154109 (2025).
\bibitem{sellie_prb26} P. Selli\'e, J.~A. Berger, and P. Romaniello, Phys. Rev. B \textbf{114}, 125117 (2026).
\bibitem{SciPost_Riva} G. Riva, T. Audinet, M. Vladaj, P. Romaniello, and J.~A. Berger, SciPost Phys. \textbf{12}, 093 (2022).
\bibitem{Demartini_JCTC2026} T. Demartini, J.~A. Berger, G. Blanchon, T. Duguet, D. Lacroix, P. Romaniello, and V. Som\`a, J. Chem. Theory Comput. \textbf{22}, 12255 (2026).
\bibitem{keizer2026} M. Keizer, S. Paggi, J.~A. Berger, P. Romaniello, and A. F\"orster, arXiv:2608.25669 (2026).
\bibitem{paggi2026} S. Paggi, J.~A. Berger, and P. Romaniello, arXiv:2607.20070 (2026).
\bibitem{HedinLundqvist69} L. Hedin and S. Lundqvist, Solid State Phys. \textbf{23}, 1 (1969).
\bibitem{Aryasetiawan98} F. Aryasetiawan and O. Gunnarsson, Rep. Prog. Phys. \textbf{61}, 237 (1998).
\bibitem{Carrascal15} D.~J. Carrascal, J. Ferrer, J.~C. Smith, and K. Burke, J. Phys.: Condens. Matter \textbf{27}, 393001 (2015).
\bibitem{Fuks13} J.~I. Fuks, M. Farzanehpour, I.~V. Tokatly, H. Appel, S. Kurth, and A. Rubio, Phys. Rev. A \textbf{88}, 062512 (2013).
\bibitem{Deur17} K. Deur, L. Mazouin, and E. Fromager, Phys. Rev. B \textbf{95}, 035120 (2017).
\bibitem{Vanzini18} M. Vanzini, L. Reining, and M. Gatti, Eur. Phys. J. B \textbf{91}, 192 (2018).
\bibitem{SagredoBurke20} F. Sagredo and K. Burke, J. Chem. Theory Comput. \textbf{16}, 7225 (2020).
\bibitem{Romaniello09} P. Romaniello, S. Guyot, and L. Reining, J. Chem. Phys. \textbf{131}, 154111 (2009).
\bibitem{Romaniello12} P. Romaniello, F. Bechstedt, and L. Reining, Phys. Rev. B \textbf{85}, 155131 (2012).
\bibitem{Orlando23} R. Orlando, P. Romaniello, and P.-F. Loos, Adv. Quantum Chem. \textbf{88}, 183 (2023).
\bibitem{ElSahili_JCTC2024} A. El-Sahili, F. Sottile, and L. Reining, J. Chem. Theory Comput. \textbf{20}, 1972 (2024).
\bibitem{Carrascal18} D.~J. Carrascal, J. Ferrer, N. Maitra, and K. Burke, Eur. Phys. J. B \textbf{91}, 142 (2018).
\bibitem{Fuks14} J.~I. Fuks and N.~T. Maitra, Phys. Rev. A \textbf{89}, 062502 (2014).
\bibitem{DiSabatino21} S. Di Sabatino, P.-F. Loos, and P. Romaniello, Front. Chem. \textbf{9}, 751054 (2021).
\bibitem{Stadele97} M. St\"adele, J.~A. Majewski, P. Vogl, and A. G\"orling, Phys. Rev. Lett. \textbf{79}, 2089 (1997).
\bibitem{Gorling99} A. G\"orling, Phys. Rev. Lett. \textbf{83}, 5459 (1999).
\bibitem{BeckeJohnson06} A.~D. Becke and E.~R. Johnson, J. Chem. Phys. \textbf{124}, 221101 (2006).
\bibitem{RomanielloBerger2026} P. Romaniello and J.~A. Berger, arXiv:2603.27329 (2026).
\bibitem{AlmbladhBarth85} C.-O. Almbladh and U. von Barth, Phys. Rev. B \textbf{31}, 3231 (1985).
\bibitem{Goossaert26} J. Goossaert, V. Gorelov, G. Volonakis, and M. Gatti, arXiv:2612.01325 (2026).
\bibitem{Godby88} R.~W. Godby, M. Schl\"uter, and L.~J. Sham, Phys. Rev. B \textbf{37}, 10159 (1988).
\bibitem{NiquetGonze04} Y. M. Niquet and X. Gonze, Phys. Rev. B \textbf{70}, 245115 (2004).
\bibitem{KlimesKresse14} J. Klime\v{s} and G. Kresse, J. Chem. Phys. \textbf{140}, 054516 (2014).
\bibitem{Perdew85} J. P. Perdew, in \textit{Density Functional Methods in Physics}, edited by R. M. Dreizler and J. da Provid\^encia, NATO ASI Series B, Vol. 123 (Plenum, New York, 1985), p. 265.
\bibitem{HellgrenGross12} M. Hellgren and E. K. U. Gross, Phys. Rev. A \textbf{85}, 022514 (2012).
\end{thebibliography}
\end{document}